\RequirePackage{fix-cm}
\documentclass[aps,prd,reprint,superscriptaddress,floatfix,altaffilletter,nofootinbib]{revtex4-2}
\usepackage{graphicx}
\usepackage{amssymb}
\usepackage{amsmath}
\usepackage[table]{xcolor}
\usepackage{relsize}
\usepackage{hyperref}
\usepackage[caption=false]{subfig}
\usepackage{xspace}
\usepackage{siunitx}
\usepackage[version=3]{mhchem}
\usepackage{pgf}
\newcommand{\dif}{\mathrm{d}}
\newcommand{\B}[1]{\ce{^{#1}B}}
\newcommand{\hep}{\textit{hep}\xspace}
\newcommand{\cossun}{{\cos\theta_\odot}}

\newcommand{\ssolar}{{\sin^2\theta_{12}}}
\newcommand{\msolar}{{\Delta m^2_{21}}}
\DeclareSIUnit{\flux}{\per\square\cm\per\second}

\begin{document}
\title{Search for solar \hep neutrinos with the Super-Kamiokande-IV dataset}
\newcommand{\AFFicrr}{\affiliation{Kamioka Observatory, Institute for Cosmic Ray Research, University of Tokyo, Kamioka, Gifu 506-1205, Japan}}
\newcommand{\AFFkashiwa}{\affiliation{Research Center for Cosmic Neutrinos, Institute for Cosmic Ray Research, University of Tokyo, Kashiwa, Chiba 277-8582, Japan}}
\newcommand{\AFFipmu}{\affiliation{Kavli Institute for the Physics and
Mathematics of the Universe (WPI), The University of Tokyo Institutes for Advanced Study,
University of Tokyo, Kashiwa, Chiba 277-8583, Japan }}
\newcommand{\AFFmad}{\affiliation{Department of Theoretical Physics, University Autonoma Madrid, 28049 Madrid, Spain}}
\newcommand{\AFFubc}{\affiliation{Department of Physics and Astronomy, University of British Columbia, Vancouver, BC, V6T1Z4, Canada}}
\newcommand{\AFFbu}{\affiliation{Department of Physics, Boston University, Boston, MA 02215, USA}}
\newcommand{\AFFuci}{\affiliation{Department of Physics and Astronomy, University of California, Irvine, Irvine, CA 92697-4575, USA }}
\newcommand{\AFFcsu}{\affiliation{Department of Physics, California State University, Dominguez Hills, Carson, CA 90747, USA}}
\newcommand{\AFFcnm}{\affiliation{Institute for Universe and Elementary Particles, Chonnam National University, Gwangju 61186, Korea}}
\newcommand{\AFFduke}{\affiliation{Department of Physics, Duke University, Durham NC 27708, USA}}
\newcommand{\AFFgifu}{\affiliation{Department of Physics, Gifu University, Gifu, Gifu 501-1193, Japan}}
\newcommand{\AFFgist}{\affiliation{GIST College, Gwangju Institute of Science and Technology, Gwangju 500-712, Korea}}
\newcommand{\AFFuh}{\affiliation{Department of Physics and Astronomy, University of Hawaii, Honolulu, HI 96822, USA}}
\newcommand{\AFFicl}{\affiliation{Department of Physics, Imperial College London , London, SW7 2AZ, United Kingdom }}
\newcommand{\AFFkek}{\affiliation{High Energy Accelerator Research Organization (KEK), Tsukuba, Ibaraki 305-0801, Japan }}
\newcommand{\AFFkobe}{\affiliation{Department of Physics, Kobe University, Kobe, Hyogo 657-8501, Japan}}
\newcommand{\AFFkyoto}{\affiliation{Department of Physics, Kyoto University, Kyoto, Kyoto 606-8502, Japan}}
\newcommand{\AFFliv}{\affiliation{Department of Physics, University of Liverpool, Liverpool, L69 7ZE, United Kingdom}}
\newcommand{\AFFmiyagi}{\affiliation{Department of Physics, Miyagi University of Education, Sendai, Miyagi 980-0845, Japan}}
\newcommand{\AFFnagoya}{\affiliation{Institute for Space-Earth Environmental Research, Nagoya University, Nagoya, Aichi 464-8602, Japan}}
\newcommand{\AFFkmi}{\affiliation{Kobayashi-Maskawa Institute for the Origin of Particles and the Universe, Nagoya University, Nagoya, Aichi 464-8602, Japan}}
\newcommand{\AFFpol}{\affiliation{National Centre For Nuclear Research, 02-093 Warsaw, Poland}}
\newcommand{\AFFsuny}{\affiliation{Department of Physics and Astronomy, State University of New York at Stony Brook, NY 11794-3800, USA}}
\newcommand{\AFFokayama}{\affiliation{Department of Physics, Okayama University, Okayama, Okayama 700-8530, Japan }}
\newcommand{\AFFosaka}{\affiliation{Department of Physics, Osaka University, Toyonaka, Osaka 560-0043, Japan}}
\newcommand{\AFFox}{\affiliation{Department of Physics, Oxford University, Oxford, OX1 3PU, United Kingdom}}
\newcommand{\AFFqmul}{\affiliation{School of Physics and Astronomy, Queen Mary University of London, London, E1 4NS, United Kingdom}}
\newcommand{\AFFregina}{\affiliation{Department of Physics, University of Regina, 3737 Wascana Parkway, Regina, SK, S4SOA2, Canada}}
\newcommand{\AFFseoul}{\affiliation{Department of Physics and Astronomy, Seoul National University, Seoul 151-742, Korea}}
\newcommand{\AFFsheff}{\affiliation{School of Mathematical and Physical Sciences, University of Sheffield, S3 7RH, Sheffield, United Kingdom}}
\newcommand{\AFFshizuokasc}{\affiliation{Department of Informatics in
Social Welfare, Shizuoka University of Welfare, Yaizu, Shizuoka, 425-8611, Japan}}
\newcommand{\AFFstfc}{\affiliation{STFC, Rutherford Appleton Laboratory, Harwell Oxford, and Daresbury Laboratory, Warrington, OX11 0QX, United Kingdom}}
\newcommand{\AFFskk}{\affiliation{Department of Physics, Sungkyunkwan University, Suwon 440-746, Korea}}
\newcommand{\AFFtodai}{\affiliation{Department of Physics, University of Tokyo, Bunkyo, Tokyo 113-0033, Japan }}
\newcommand{\AFFtit}{\affiliation{Department of Physics, Institute of Science Tokyo, Meguro, Tokyo 152-8551, Japan }}
\newcommand{\AFFtus}{\affiliation{Department of Physics and Astronomy, Faculty of Science and Technology, Tokyo University of Science, Noda, Chiba 278-8510, Japan }}
\newcommand{\AFFtriumf}{\affiliation{TRIUMF, 4004 Wesbrook Mall, Vancouver, BC, V6T2A3, Canada }}
\newcommand{\AFFtokai}{\affiliation{Department of Physics, Tokai University, Hiratsuka, Kanagawa 259-1292, Japan}}
\newcommand{\AFFtsinghua}{\affiliation{Department of Engineering Physics, Tsinghua University, Beijing, 100084, China}}
\newcommand{\AFFynu}{\affiliation{Department of Physics, Yokohama National University, Yokohama, Kanagawa, 240-8501, Japan}}
\newcommand{\AFFllr}{\affiliation{Ecole Polytechnique, IN2P3-CNRS, Laboratoire Leprince-Ringuet, F-91120 Palaiseau, France }}
\newcommand{\AFFbari}{\affiliation{ Dipartimento Interuniversitario di Fisica, INFN Sezione di Bari and Universit\`a e Politecnico di Bari, I-70125, Bari, Italy}}
\newcommand{\AFFnapoli}{\affiliation{Dipartimento di Fisica, INFN Sezione di Napoli and Universit\`a di Napoli, I-80126, Napoli, Italy}}
\newcommand{\AFFroma}{\affiliation{INFN Sezione di Roma and Universit\`a di Roma ``La Sapienza'', I-00185, Roma, Italy}}
\newcommand{\AFFpadova}{\affiliation{Dipartimento di Fisica, INFN Sezione di Padova and Universit\`a di Padova, I-35131, Padova, Italy}}
\newcommand{\AFFkeio}{\affiliation{Department of Physics, Keio University, Yokohama, Kanagawa, 223-8522, Japan}}
\newcommand{\AFFwinnipeg}{\affiliation{Department of Physics, University of Winnipeg, MB R3J 3L8, Canada }}
\newcommand{\AFFkcl}{\affiliation{Department of Physics, King's College London, London, WC2R 2LS, UK }}
\newcommand{\AFFwarwick}{\affiliation{Department of Physics, University of Warwick, Coventry, CV4 7AL, UK }}
\newcommand{\AFFral}{\affiliation{Rutherford Appleton Laboratory, Harwell, Oxford, OX11 0QX, UK }}
\newcommand{\AFFwu}{\affiliation{Faculty of Physics, University of Warsaw, Warsaw, 02-093, Poland }}
\newcommand{\AFFbcit}{\affiliation{Department of Physics, British Columbia Institute of Technology, Burnaby, BC, V5G 3H2, Canada }}
\newcommand{\AFFtohoku}{\affiliation{Department of Physics, Faculty of Science, Tohoku University, Sendai, Miyagi, 980-8578, Japan }}
\newcommand{\AFFicise}{\affiliation{Institute For Interdisciplinary Research in Science and Education, ICISE, Quy Nhon, 55121, Vietnam }}
\newcommand{\AFFilance}{\affiliation{ILANCE, CNRS - University of Tokyo International Research Laboratory, Kashiwa, Chiba 277-8582, Japan}}
\newcommand{\AFFibs}{\affiliation{Center for Underground Physics, Institute for Basic Science (IBS), Daejeon, 34126, Korea}}
\newcommand{\AFFglasgow}{\affiliation{School of Physics and Astronomy, University of Glasgow, Glasgow, Scotland, G12 8QQ, United Kingdom}}
\newcommand{\AFFoecu}{\affiliation{Media Communication Center, Osaka Electro-Communication University, Neyagawa, Osaka, 572-8530, Japan}}
\newcommand{\AFFminn}{\affiliation{School of Physics and Astronomy, University of Minnesota, Minneapolis, MN  55455, USA}}
\newcommand{\AFFsilesia}{\affiliation{August Che\l{}kowski Institute of Physics, University of Silesia in Katowice, 75 Pu\l{}ku Piechoty 1, 41-500 Chorz\'{o}w, Poland}}
\newcommand{\AFFtoyama}{\affiliation{Faculty of Science, University of Toyama, Toyama City, Toyama 930-8555, Japan}}
\newcommand{\AFFbmcc}{\affiliation{Science Department, Borough of Manhattan Community College / City University of New York, New York, New York, 1007, USA.}}
\newcommand{\AFFnumazu}{\affiliation{National Institute of Technology, Numazu College, Numazu, Shizuoka  410-8501, Japan}}
\newcommand{\AFFniihama}{\affiliation{National Institute of Technology, Niihama College, Niihama, Ehime  792-8580, Japan}}
\newcommand{\AFFucas}{\affiliation{School of Physical Sciences, University of Chinese Academy of Sciences, Beijing 101408, China}}
\newcommand{\AFFtsukuba}{\affiliation{Faculty of Pure and Applied Sciences, University of Tsukuba, Tsukuba, Ibaraki, 305-8571, Japan}}

\AFFicrr
\AFFkashiwa
\AFFmad
\AFFbmcc
\AFFbu
\AFFbcit
\AFFuci
\AFFcsu
\AFFucas
\AFFcnm
\AFFduke
\AFFllr
\AFFgifu
\AFFgist
\AFFglasgow
\AFFuh
\AFFibs
\AFFicise
\AFFicl
\AFFbari
\AFFnapoli
\AFFpadova
\AFFroma
\AFFilance
\AFFkeio
\AFFkek
\AFFkcl
\AFFkobe
\AFFkyoto
\AFFliv
\AFFminn
\AFFmiyagi
\AFFnagoya
\AFFkmi
\AFFpol
\AFFniihama
\AFFnumazu
\AFFsuny
\AFFokayama
\AFFoecu
\AFFox
\AFFral
\AFFseoul
\AFFsheff
\AFFshizuokasc
\AFFsilesia
\AFFstfc
\AFFskk
\AFFtsukuba
\AFFtohoku
\AFFtodai
\AFFipmu
\AFFtit
\AFFtus
\AFFtoyama
\AFFtriumf
\AFFtsinghua
\AFFwu
\AFFwarwick
\AFFwinnipeg
\AFFynu

\author{Y.~Wu}
\AFFicrr
\author{K.~Abe}
\AFFicrr
\AFFipmu
\author{Y.~Asaoka}
\AFFicrr
\AFFipmu
\author{M.~Harada}
\AFFicrr
\author{Y.~Hayato}
\AFFicrr
\AFFipmu
\author{K.~Hiraide}
\AFFicrr
\AFFipmu
\author{T.~H.~Hung}
\AFFicrr
\author{K.~Ieki}
\author{M.~Ikeda}
\AFFicrr
\AFFipmu
\author{J.~Kameda}
\AFFicrr
\AFFipmu
% ...

\collaboration{The Super-Kamiokande Collaboration}
\noaffiliation
 
\begin{abstract}
We report a search for solar \hep neutrinos using the full Super-Kamiokande-IV
solar neutrino data set, corresponding to 2970 live days. The analysis uses a
two-dimensional binned Poisson likelihood in reconstructed recoil-electron
energy and solar angle, with separate \B8 and \hep templates. The signal
templates include standard three-flavor oscillation effects using the precise
oscillation parameters measured with 59.1 days of JUNO reactor-neutrino data.
Using the Feldman--Cousins method, the frequentist profiled likelihood ratio fit gives
\(\Phi_{hep}=\SI{10(15:8)e3}{\flux}\) at 68.3\% confidence. The one-sided
90\% confidence level (C.L.) upper limit is \(\Phi_{hep}<\SI{29e3}{\flux}\).
The observed excess over the zero-flux hypothesis has a one-sided
Gaussian-equivalent significance of \(0.8\sigma\).
The Bayesian 68.3\% highest-posterior-density credible intervals
(90\% upper limits) are \([0,21]\) (\(<32\)) for SK-IV alone and
\([4.8,20]\) (\(<24\)) for the combined SK-IV and SNO analysis, in units of
\(10^3\,\mathrm{cm}^{-2}\mathrm{s}^{-1}\).
The estimated uncertainty is dominated by the detector energy scale and
energy resolution systematics. The result is consistent with zero flux, standard solar
model predictions and previous dedicated measurements.
The two-dimensional fitting framework established in this study can also be
used by future higher-exposure solar \hep searches in large water-Cherenkov
detectors.
\end{abstract}

\maketitle

\section{Introduction}
Solar neutrino measurements have played a central role in establishing both
neutrino flavor conversion and the picture of nuclear fusion in the solar core.
The solar neutrino deficit was first seen by Homestake~\cite{Davis:1968cp}
and was later confirmed by real-time measurements in
Kamiokande-II~\cite{Kamiokande-II:1989hkh} and by the gallium experiments
SAGE, GALLEX, and GNO~\cite{Abazov:1991rx,GALLEX:1992gcp,GNO:2000avz}.
The solar neutrino problem is now well explained by the large mixing angle
(LMA) solution of neutrino mixing~\cite{Maki:1962mu,Pontecorvo:1967fh} with
Mikheyev--Smirnov--Wolfenstein (MSW) matter
effects~\cite{Mikheyev:1985zog,Wolfenstein:1977ue}.
This LMA MSW
interpretation was established by solar neutrino data,
especially from Super-Kamiokande~\cite{PhysRevLett.86.5651} and SNO~\cite{SNO:2001kpb,SNO:2002tuh}, together with
KamLAND reactor antineutrino data~\cite{KamLAND:2002uet}, assuming CPT invariance.

In the high-energy regime relevant to \B8 and \hep neutrinos, \(E_\nu\gtrsim
\SI{5}{MeV}\), matter effects make the solar neutrino survival probability
approximately \(P_{ee}\approx\ssolar\). Measurements using neutrino--electron
elastic scattering (ES) and charged-current (CC) interactions therefore
constrain, schematically, the electron-flavor flux
\(\Phi_{\nu_e}\simeq \ssolar\Phi_{\rm total}\). The 59.1-day JUNO reactor
result~\cite{JUNO:2511.14593} provides a precise external constraint on
$\ssolar$, allowing ES and CC measurements to yield a more precise estimate of
the total solar-neutrino flux. This returns solar neutrino observations to
their original role as
probes of solar core conditions~\cite{Zaidel:2025kdk} and possible oscillatory
motions~\cite{Lopes_2014,hatta2026solarneutrinofluxfluctuations}.
Precision measurements of the
$pp$, \ce{^7Be}, $pep$, \B8, and CNO components remain central to current
solar neutrino measurements~\cite{Xu:2022wcq}.

In contrast, the \hep neutrino component, produced in the rare reaction
\ce{^3He + p -> ^4He + e+ + \nu_e}, remains unmeasured.
Table~\ref{tab:hep-flux-summary} summarizes current theoretical predictions
and experimental measurements. Standard solar models (SSMs) predict
a \hep flux of order \SI{8e3}{\per\square\cm\per\second}, three orders
of magnitude below the \B8 flux~\cite{BP2004,SolarfusionIII}. At the same time,
\hep neutrinos extend to the highest energies in the proton--proton chain, with
an endpoint near \SI{18.8}{MeV}. Because the \hep production profile depends on the
\ce{^3He} distribution in the solar core and has a relatively large radial extent, it is sensitive
to nonstandard models, especially with core mixing~\cite{Fiorentini_1998,Sienkiewicz_1990}.
An eventual observation could therefore provide a complementary test of
solar core structure. Early searches by
SK~\cite{PhysRevLett.86.5651} and SNO~\cite{SNO:2006dke} set upper limits rather
than establishing a signal. The most recent measurement is from the
three-phase SNO analysis~\cite{PhysRevD.102.062006}, which used both a
single-bin counting analysis and an unbinned likelihood fit, with Bayesian
credible intervals obtained by marginalizing the fitted parameters. That
analysis reported a 68.3\% credible interval for
\(\Phi_{hep}\in[5.1,23]\times10^3\,\si{\flux}\), together with a one-sided upper limit of
\(\Phi_{hep}<30\times10^3\,\mathrm{cm}^{-2}\mathrm{s}^{-1}\) at
90\% credibility. A global solar neutrino fit that treated \hep as a free flux component
found \(\Phi_{hep}=19^{+12}_{-9}\times10^3\,\mathrm{cm}^{-2}\mathrm{s}^{-1}\),
consistent with both the standard solar model expectation and the dedicated
experimental limits~\cite{Bergstrom:2016cbh}.

\begin{table*}[t]
\setlength{\tabcolsep}{3pt}
\caption{Summary of theoretical solar \hep flux predictions and past
experimental results. C.L. denotes confidence level. The uncertainty in the astrophysical $S$ factor for
\hep fusion dominates the theoretical predictions; most solar models adopt
30\%~\cite{solarfusionII}, whereas BP2004 uses 15\%~\cite{Park:2002yp}.
The relative uncertainty on the \hep flux of the K2 solar models~\cite{Kunitomo:2025amv}
uses the value in Table~7 of the B16 models~\cite{Vinyoles:2016djt}.}
\label{tab:hep-flux-summary}
\begin{ruledtabular}
\begin{tabular}{@{}llll@{}}
Source & $\Phi_{hep}\ [10^3\unit{\flux}]$ & \multicolumn{2}{l}{} \\
\hline
\multicolumn{2}{l}{\textbf{Past experimental results}} & \multicolumn{2}{l}{Interpretation} \\
SK-I~\cite{Super-Kamiokande:2005wtt} & \num{<73} & \multicolumn{2}{l}{Frequentist 90\% C.L. upper limit} \\
SNO-I~\cite{SNO:2006dke} & \num{<23} & \multicolumn{2}{l}{Frequentist 90\% C.L. upper limit} \\
Global fit~\cite{Bergstrom:2016cbh} & \num{19(12:9)} & \multicolumn{2}{l}{Bayesian 68.3\% credible interval} \\
SNO-I--III~\cite{PhysRevD.102.062006} & \num{<30} & \multicolumn{2}{l}{Bayesian 90\% credible upper limit} \\
SNO-I--III~\cite{PhysRevD.102.062006} & \([\num{5.1},\num{23}]\) & \multicolumn{2}{l}{Bayesian 68.3\% credible interval} \\
\hline
\multicolumn{2}{l}{\textbf{Theoretical flux predictions}} & Abundance & Features \\
BP2004~\cite{BP2004} & \num{7.88(1.26)} & GS98 & -- \\
B23-GS98~\cite{B23Fluxes,Grevesse:1998bj} & \num{7.95(2.42)} & GS98 & -- \\
B23-AGSS09~\cite{B23Fluxes,Asplund:2009fu} & \num{8.22(2.50)} & AGSS09 & -- \\
B23-C11~\cite{B23Fluxes,Caffau:2011abundances} & \num{8.10(2.46)} & Caffau11 & -- \\
B23-AAG21~\cite{B23Fluxes,Asplund:2021abundances} & \num{8.16(2.49)} & AAG21 & -- \\
B23-MB22m~\cite{B23Fluxes,Magg:2022abundances} & \num{7.92(2.43)} & MB22-met & Meteoritic Z measurements \\
B23-MB22p~\cite{B23Fluxes,Magg:2022abundances} & \num{7.93(2.42)} & MB22-phot & Photospheric Z measurements \\
K2-A09~\cite{K2Fluxes} & \num{7.59(2.30)} & AGSS09 & steady Z accretion \\
K2-MZvar-A09~\cite{K2Fluxes} & \num{7.55(2.29)} & AGSS09 & variable Z accretion \\
K2-MZvar-TM~\cite{K2Fluxes} & \num{7.67(2.33)} & AAG21 & \shortstack[l]{variable Z accretion\\+ turbulent mixing} \\
\end{tabular}
\end{ruledtabular}
 \end{table*}

In water-Cherenkov detectors, the \hep search through neutrino--electron
elastic scattering is difficult because the measured recoil-electron spectrum
is only an indirect representation of the incident-neutrino spectrum, and a
large target mass, low backgrounds, and sufficient energy resolution must be
achieved simultaneously. The tiny \hep component must therefore be extracted
from the endpoint region, where the falling \B8 tail and detector energy
response make a detailed shape analysis necessary.
Beyond detector performance, the present uncertainty in the \B8 neutrino spectrum
itself remains an important limitation. Thus, the
high-energy \B8 spectrum and the solar \hep flux are coupled open
questions in precision solar neutrino measurements~\cite{SolarfusionIII}.

On the theoretical side, the astrophysical $S$-factor governing the $^3\text{He} + p$ reaction cannot be determined directly
from laboratory data and must be calculated from nuclear
theory~\cite{BP2004,SolarfusionIII}. Benchmark calculations by Marcucci
\emph{et al.}~\cite{Marcucci:2000xy} and Park
\emph{et al.}~\cite{Park:2002yp} established the standard scale for the \hep
rate. Dedicated modern calculations of the emitted-neutrino spectrum
and associated shape corrections are still lacking~\cite{SolarfusionIII}. A
measurement of \hep would therefore test both a rare branch of solar fusion and
the theoretical inputs used to interpret it.

In this work, we present a search for solar \hep neutrinos using the full Super-Kamiokande (SK)-IV
solar neutrino data set from October 2008 to May 2018, corresponding to 2970 live days. The detector
configuration, calibration, simulation tuning, reconstruction, and event
reduction are the same as those established in the standard SK-IV solar neutrino
analysis~\cite{PhysRevD.109.092001}, and are reviewed in Secs.~\ref{sec:detector}--\ref{sec:simcalib}. The main difference is the
signal-extraction strategy: we jointly fit the reconstructed recoil-electron
energy and solar angle with a binned Poisson likelihood and separated \B8 and
\hep signal templates. The finer endpoint energy bins then exploit the
detailed shape difference between the \B8 and \hep recoil spectra, similar to the likelihood
approach used by SNO~\cite{PhysRevD.102.062006}. The analysis method and
systematic treatment are described in Sec.~\ref{sec:analysis}, and the fit
results are presented in Sec.~\ref{sec:results}. In Sec.~\ref{sec:prospects},
we discuss prospects for \hep neutrino searches. In the final section, we conclude this study.

\section{Super-Kamiokande} \label{sec:detector}
Super-Kamiokande (SK) is a large water-Cherenkov detector located under Mt.~Ikenoyama in
Kamioka, Japan, at a depth of about 1000~m underground. The detector contains 50~kton of
ultra-pure water in a cylindrical tank. The inner detector (ID), which provides the target
mass for solar neutrino interactions, contains 32~kton of water and is viewed by 11,129
20-inch PMTs with about 40\% photocathode coverage. The outer detector is optically
separated from the ID, viewed by 1,885 8-inch PMTs, and used primarily as a veto against
cosmic-ray muons entering the detector. For solar neutrino analyses, the standard fiducial
volume is 22.5~kton, defined by requiring the reconstructed vertex to be more
than 2~m from the nearest ID wall~\cite{Fukuda:2002uc}.

The present work uses the SK-IV phase, which began in September 2008 after the installation
of the QBEE front-end electronics. The QBEE electronics digitize the charge and
timing of each PMT signal. The online data-acquisition computers then sort these
signals in time and form event triggers in software~\cite{Nishino:2009zu,PhysRevD.109.092001}. The phase
continued until May 2018, when the detector was shut down for refurbishment prior to
gadolinium loading~\cite{Super-Kamiokande:2021the}. Throughout this period, SK operated with continuous water
circulation, regular source calibrations, and dedicated monitoring of optical and PMT
conditions~\cite{Abe:2013gga,PhysRevD.109.092001}.
This long and comparatively stable running period is one reason SK-IV is the natural phase
for a dedicated \hep analysis. It combines
the 40\% ID photocathode coverage and nearly a decade of continuous operation
under a common calibration framework. For an endpoint
measurement driven by small spectral distortions, the stability of the detector response and
the repeated calibration data are as important as the total live time.

\section{Dataset, event selection and reconstruction}
\label{sec:datarec}
This analysis uses the full SK-IV solar neutrino dataset from
October 2008 to May 2018, corresponding to 2970 live days after the standard solar
run-quality selection~\cite{PhysRevD.109.092001}. As in previous SK solar analyses, short
runs, calibration runs, and runs with hardware or software problems are removed.
The online trigger searches the time-ordered PMT-hit stream for clusters within
a 200~ns sliding window. In May 2015, the trigger threshold was lowered
from 34 to 31 hit PMTs within this window. In addition,
events below 5.49~MeV were
excluded during the 2018 water-convection study due to temporarily elevated radioactive
background~\cite{PhysRevD.109.092001}.

Since the dataset, reconstruction, and reduction are the same as in the standard SK-IV
solar neutrino analysis, we summarize here only the features most relevant to a
\hep search. For each candidate event, the vertex is reconstructed from PMT timing information, the recoil
electron direction from the Cherenkov hit pattern, and the total electron energy from the
corrected effective number of prompt PMT hits, $N_{\mathrm{eff}}$~\cite{Super-Kamiokande:2005wtt}.
For a \hep analysis, the key information lies in the detailed recoil-energy spectrum near the
\B8 endpoint, so the energy reconstruction and its resolution are especially important.

In the full-period SK-IV solar analysis, the $N_{\mathrm{eff}}$ reconstruction was improved
in several ways: explicit correction for the long-term PMT gain drift, PMT-by-PMT dark-rate
corrections, a more realistic treatment of the geometrical PMT acceptance, an updated
description of the non-uniform water attenuation, and a revised relative PMT quantum
efficiency calibration~\cite{PhysRevD.109.092001}. These changes improve the
temporal stability and spatial uniformity of $N_{\mathrm{eff}}$, and hence of
the reconstructed energy, over nearly a decade of operation. For simulated
electrons generated uniformly throughout the ID, the standard deviation of the
relative position dependence of $N_{\mathrm{eff}}$ decreases from 1.7\% with
the previous reconstruction to 0.5\% with the improved
reconstruction~\cite{PhysRevD.109.092001}. This improved energy uniformity is
critical for extracting the \hep recoil-electron spectrum near the \B8 endpoint.

The event reduction is similarly inherited from the standard SK-IV solar analysis. After a
first reduction against instrumental noise and obvious non-physical events, the dominant
background above about 6~MeV is spallation from cosmic-ray muons. The original
SK solar analyses used a likelihood based on the time since the previous muon, the distance
to its track, and the excess muon light~\cite{Super-Kamiokande:2005wtt}. For the full
SK-IV dataset, this treatment was significantly upgraded by combining three ingredients:
direct neutron-cluster tagging for hadronic showers using the wide-band
intelligent trigger system, a self-veto that rejects multiple likely
spallation decays associated with a common parent muon, and a retuned
likelihood that uses improved muon reconstruction and a
shower-position variable~\cite{scott2021,Carminati:2015jna,PhysRevD.109.092001}.
Over the full dataset, these improvements reduce the effective spallation dead time to
10.2\% and increase the accepted solar signal by about 12\% relative to the previous SK-IV
selection~\cite{scott2021,PhysRevD.109.092001}.

Other reduction steps, such as the ambient cut, external-event cut, and tighter fiducial
requirements, are mainly important below about 6~MeV, where radioactive and detector-edge
backgrounds dominate~\cite{SKsolar2016,Nakano:2017rsy,Nakano:2019bnr}. They are retained unchanged
here, but they do not significantly affect the \hep sensitivity. The corresponding
selection-related systematic uncertainties are estimated using the same procedure as in the
full-period SK-IV solar analysis: trigger efficiency from time-dependent Monte Carlo around
the threshold, reduction efficiencies from comparisons of LINAC data and simulation, and vertex
shift from calibration data, such as Ni-Cf, compared with simulation~\cite{Abe:2013gga,PhysRevD.109.092001}.

\section{Simulation and calibration}
\label{sec:simcalib}
\subsection{Simulation} \label{sub:Simulation}

Signal templates are generated using the same solar neutrino Monte Carlo framework as in the
standard SK-IV solar analysis. On the neutrino side, we use the Winter spectrum~\cite{Winter2006} for the \B8
component and the standard Bahcall reference spectrum tabulation for \hep~\cite{hep}. For
the reference flux in the simulation, the \B8 rate is taken from the SNO
neutral-current result $\Phi_{\B8}^{\rm SNO\mbox{-}NC}$=\SI{5.25e6}{\flux}~\cite{PhysRevC.88.025501}, while the \hep
rate is normalized to the BP2004 standard solar model scale $\Phi_{hep}^{\rm BP2004}$=\SI{7.88e3}{\flux}~\cite{BP2004}.
Oscillation effects and the Earth--Sun distance correction are not applied at the generation
stage; they are incorporated later when the final signal templates are constructed.

On the detector side, the interaction is neutrino--electron elastic scattering, generated
with radiative corrections following Ref.~\cite{Bahcall:1995mm}. The detector simulation is based on the
SK-specific \textsc{Geant3} framework~\cite{Geant3}, with time-dependent detector conditions propagated
into the response model. In particular, the water
transparency, the top-bottom asymmetry of the optical response, the PMT gain, and the PMT
dark rate are treated as time-dependent inputs~\cite{Fukuda:2002uc,PhysRevD.109.092001}. Solar-neutrino directions are sampled using
the actual detector livetime, so that the simulated solar-angle distribution matches the
zenith and seasonal exposure of the data.

\subsection{Detector calibration} \label{sub:Calibration}

The dedicated source calibrations are complemented by continuous monitoring of the detector
optical and PMT conditions. During SK-IV, the water is continuously recirculated and purified,
the top-bottom asymmetry of the optical response is monitored with auto-Xe and Ni-Cf systems,
and the water transparency is measured with stopping-muon decay electrons~\cite{Abe:2013gga,PhysRevD.109.092001}.
At the same time, the PMT gain and dark rate are monitored run by run. The full-period
SK-IV solar analysis showed that the PMT gain drift was no longer negligible over the entire
10-year operational period. It introduced an explicit correction for it in both reconstruction and
simulation~\cite{PhysRevD.109.092001}. Together with the improved treatment of light
attenuation and PMT acceptance, this monitoring keeps the energy scale under sub-percent control.

For the present measurement, the most important dedicated calibration is the electron LINAC,
which injects electrons directly into the detector and therefore closely reproduces
the recoil-electron topology of solar neutrino elastic scattering~\cite{Nakahata:1998pz}.
The LINAC covers total electron energies from 4.4 to 18.9~MeV and, in SK-IV, was deployed at
nine positions in the detector. This feature makes it the primary tool for setting the absolute
energy scale and for validating the detector model in the same energy range relevant to the
\B8 endpoint and \hep signal.

In the full-period SK-IV analysis, good-quality LINAC data from 2010, 2012, 2016, and 2017
were compared with simulation after tuning a single overall absolute scale parameter,
principally through the PMT quantum-efficiency normalization~\cite{PhysRevD.109.092001}.
Because one global tuning cannot simultaneously remove all data--MC differences across
multiple energies and nine detector positions, a residual pattern remains after the tuning.
This residual spread of the post-tuning data--MC difference quantifies the remaining
non-uniformity of the detector response: the extent to which the
$N_{\mathrm{eff}}$ reconstruction does not perfectly reproduce the real detector
energy response across all LINAC energies and positions. It contributes
$\pm0.40\%$ to the SK-IV energy scale uncertainty~\cite{PhysRevD.109.092001}.

The LINAC, however, can inject electrons only vertically downward. The complementary
calibration of directional dependence and long-term detector stability is therefore provided
by the DT calibration source, which produces \ce{^{16}N} decays at many positions throughout
the detector~\cite{Blaufuss:2000tp}. In SK-IV, DT data were taken at 35 positions and used
to monitor the relative energy scale variation with time, radius, height, and detector
direction~\cite{PhysRevD.109.092001}. After accounting for the overall offset between data
and simulation, the remaining variations are within about $\pm0.5\%$, and the directional
component assigned to the SK-IV energy scale budget is $\pm0.10\%$~\cite{PhysRevD.109.092001}.
Thus, the DT source does not set the absolute scale, but it is essential for validating that
the LINAC-calibrated response remains stable across the detector volume and
over time. The time variation of the energy scale is also evaluated with a
natural \ce{^{16}N} calibration source, produced by cosmic-ray muon capture and
conversion processes on \ce{^{16}O}~\cite{Super-Kamiokande:2025tsv}.
Although the statistics are limited, the monitoring results
are consistent with the DT calibration results.

Combining the position-dependent data--MC discrepancy ($\pm0.34\%$), the Ge-detector uncertainty in the
LINAC beam energy ($\pm0.21\%$), and the uncertainty in extrapolating the calibration to other
periods with different water transparency via decay electrons of stopping muons ($\pm0.11\%$),
and the directional dependence from DT ($\pm0.10\%$), this yields a total absolute
energy scale uncertainty of $\pm0.42\%$\footnote{\label{fn:skiv-response-history}Previous publication~\cite{PhysRevD.109.092001}
prints \(\pm0.48\%\) (\(\pm0.40\%\) position-dependent discrepancy), but
the actual analysis in that reference used the updated \(\pm0.42\%\)
following the quantum-efficiency table update. Its actual analysis also used
the updated resolution parameterization in Eq.~\eqref{eq:skiv-energy-resolution},
rather than the printed form
\(\sigma(E)=-0.05525+0.3162\sqrt{E}+0.04572E\).}. This quantity is one of the
dominant systematics in the present \hep fit.

After the absolute energy scale is fixed, the nominal energy and angular resolutions are
obtained from simulated electrons with known true energy and direction. The role of the LINAC
data is then to constrain the residual difference between data and simulation in those
resolution models.

For the energy response, the widths of the reconstructed LINAC energy
distributions are compared between data and Monte Carlo, yielding an energy resolution
uncertainty at the few-percent level across the solar neutrino energy range~\cite{PhysRevD.109.092001}.
A limitation of the LINAC calibration data is that the reconstructed-energy
distribution contains a high-energy tail from injections with two or more
electrons. The single-electron response can therefore be compared between data
and simulation only within approximately two Gaussian standard deviations of
the peak; beyond this range, the LINAC spectrum is contaminated by
multiple-electron events.
This is the other dominant detector uncertainty for the
present \hep analysis because it directly controls how the steeply falling \B8 endpoint tail
is smeared into the region where \hep events are expected.

The updated SK-IV energy-resolution curve is parameterized as
\begin{equation}
\sigma(E)=-0.112920+0.356440\sqrt{E}+0.0396389E,
\label{eq:skiv-energy-resolution}
\end{equation}
where \(E\) is the electron total energy in MeV and \(\sigma(E)\) is in MeV.

Since the electron beam direction is
known, the same calibration data also test the angular resolution model. The remaining
angular resolution difference between data and simulation is small, corresponding to a
0.1--0.2\% effect on the extracted solar neutrino signal in the standard solar analysis~\cite{Nakahata:1998pz,PhysRevD.109.092001}.

There are also smaller detector uncertainties associated with trigger efficiency, reduction
efficiency, and vertex shift. In the SK-IV solar analysis used here, these are evaluated using
time-dependent simulations near the threshold, comparisons of LINAC data and simulations, and
calibration data such as Ni-Cf, using procedures inherited from previous SK
phases~\cite{Abe:2013gga,hasegawa2019solar}.

\section{Analysis method}\label{sec:analysis}

The goal of this work is to extract the solar \hep neutrino flux from the SK-IV solar neutrino candidates by exploiting
both the recoil-electron energy spectrum and the forward solar-angle distribution.
The \hep
signal is much smaller than the dominant \B8 component and sits on top of
non-solar-neutrino backgrounds that are approximately isotropic in solar angle.
Unlike the standard SK oscillation analysis, which constrains oscillation
parameters using the ratio of the measured solar-neutrino spectrum to the
unoscillated expectation, the present fit is designed
for explicit \B8--\hep separation.

\begin{figure}[htp]
  \centering
    \includegraphics[width=0.48\linewidth]{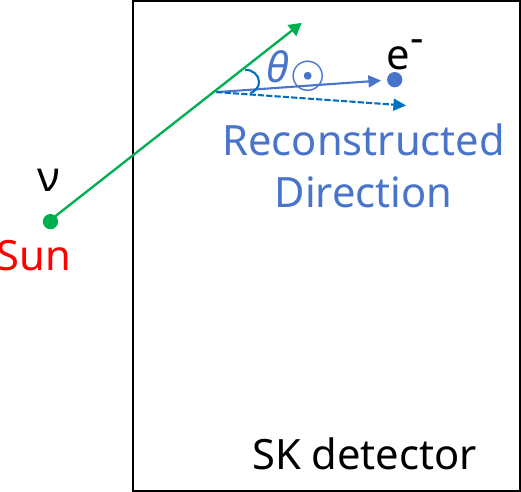}
  \caption{Definition of the recoil-electron solar angle $\theta_\odot$.}
  \label{fig:solaranglecartoon}
\end{figure}

We denote the reconstructed recoil-electron total energy by $E_e$ and the
cosine of the \emph{solar angle} by $\cos\theta_\odot$, where $\theta_\odot$ is
the angle between the reconstructed electron direction and the solar direction,
as shown in Fig.~\ref{fig:solaranglecartoon}.

For the spectrum measurement, the standard SK solar neutrino
analysis~\cite{PhysRevD.109.092001} extracts solar neutrino counts in each
reconstructed-energy bin \(I_i\equiv
[E_{e,i}^{\mathrm{low}},E_{e,i}^{\mathrm{high}})\)
with a one-dimensional unbinned maximum likelihood, described in Sec.~IV.A of
Ref.~\cite{SKsolar2016}:
\begin{equation}
  \begin{aligned}
    \mathcal{L}_i &= {\rm e}^{-(B_i+S_i)} \prod_{k=1}^{n_i} \\
    &\quad\times\left(B_i \cdot b_i(\cossun_{ik}) + S_i \cdot s_i(\cossun_{ik})\right), \\
    s_i(\cossun) &\equiv p_i^{\B8+\hep}(\cossun)
  \end{aligned}
  \label{eq:solfit}
\end{equation}
where $B_i$ and $S_i$ are the background counts and total \B8+\hep solar neutrino
events in energy bin \(I_i\).
Here $s_i$ is the energy-conditioned signal probability density function (PDF)
in solar angle for events in energy bin $i$,
\(p_i^{\B8+\hep}(\cossun)\equiv
p^{\B8+\hep}(\cossun|E_e\in I_i)\),
constructed from MC events generated with the nominal \B8+\hep mixture.

The corresponding unoscillated reconstructed-energy spectra $f^\nu(E_e)$ are
also obtained from MC samples using the same energy-bin definition.

The measured count $S_i$ is then divided by the unoscillated MC expectation to
obtain a measured spectrum ratio $d_i$. A separate Gaussian
$\chi^2_{\rm spec}=-2\ln\mathcal{L}_{\rm spec}$ is then used for the oscillation
analysis, with both energy-correlated and uncorrelated systematics included as
described in Eq.~(24) of Ref.~\cite{PhysRevD.109.092001}. When the fitted solar
signal count is small, the likelihood in an individual energy bin can be
asymmetric and non-parabolic. Its Gaussian approximation therefore requires
sufficient counts, so previous analyses used a wide high-energy bin,
$E_e\in[16,20]$~MeV, to compensate for the
rapidly falling solar neutrino rate at the endpoint.
This wide endpoint bin is therefore a practical choice for the Gaussian
spectrum fit under low-statistics conditions.

This analysis instead uses a \emph{joint} 2D Poisson likelihood in the two-dimensional observable space
$(E_e,\cos\theta_\odot)$
that simultaneously constrains the \B8 and \hep signals and the backgrounds, while incorporating
systematic uncertainties as fully correlated across $E_e$ and $\cossun$ bins.

$E_e$ bins are indexed by $i$, and $\cossun$ bins are indexed by $l$.
The observed number of events in bin $(i,l)$ is denoted $O_{il}$.
The expected number of events is $\mu_{il}$, modeled as the sum of background, \B8, and \hep
contributions,
\begin{equation}
\label{eq:mu_def}
\begin{aligned}
\mu_{il}(\boldsymbol{\theta})&=
B_i\,b_{il}(\delta_{\mathrm{bg}})
+\Phi_{\B8}\,M^{\B8}_{il}(\{\delta_X\})\\
&\quad+\Phi_{hep}\,M^{\hep}_{il}(\{\delta_X\}) \,.
\end{aligned}
\end{equation}
where $\boldsymbol{\theta}\equiv\{\Phi_{hep},\Phi_{\B8},\{B_i\},\{\delta_X\}\}$.
Here $B_i$ is the background count in energy bin $i$, and $b_{il}$ is the
background angular shape in that bin, normalized such that
$\sum_l b_{il}=1$ (Sec.~\ref{sub:background}).
The signal templates $M^{\B8}_{il}$ and $M^{\hep}_{il}$ encode the predicted 2D distributions
for \B8 and \hep after the full detector simulation, reconstruction, and event selection, and
include the effects of neutrino oscillations through an $E_e$-dependent
effective oscillation factor
(Sec.~\ref{sub:signalPDF}).
They give the expected selected counts per unit total flux for the SK-IV exposure.
The set \(\{\delta_X\}\) comprises all constrained systematic pulls, including
the physics and detector effects on the signal templates and the background
angular-shape pull \(\delta_{\mathrm{bg}}\).

The likelihood is constructed as a product of Poisson probabilities over all 2D bins, multiplied
by Gaussian constraint terms for the systematic pull parameters:
\begin{equation}
\label{eq:likelihood}
\begin{aligned}
\mathcal{L}(\boldsymbol{\theta})
&=
\left[\prod_{i,l}\frac{\mu_{il}(\boldsymbol{\theta})^{O_{il}}e^{-\mu_{il}(\boldsymbol{\theta})}}{O_{il}!}\right]
\left[\prod_{X}\exp\!\left(-\frac{\delta_X^2}{2}\right)\right],\\
\boldsymbol{\theta}
&\equiv (\Phi_{hep},\Phi_{\B8},\{B_i\},\{\delta_X\}).
\end{aligned}
\end{equation}

The parameter of interest is the absolute \hep flux $\Phi_{hep}$; all other parameters are treated
as nuisance parameters and are profiled (or equivalently, optimized) when constructing the
profile likelihood as a function of $\Phi_{hep}$ (Sec.~\ref{sub:fitter}).

Compared with the two-step standard SK solar neutrino analysis based on
Eq.~(\ref{eq:solfit}), the present fit is designed specifically for \B8--\hep
separation. Separate \B8 and \hep templates are constructed, and the Poisson
formulation does not require large event counts in each energy bin. This allows
finer energy bins near the \B8 endpoint, where the \B8 and \hep spectral
shapes differ most strongly. The solar-angle coordinate is divided into 800
bins for the numerical implementation of the binned Poisson likelihood; this
fine division approximates the unbinned solar-angle fit used in the standard SK
analysis.

\subsection{Signal modeling and 2D templates}
\label{sub:signalPDF}

Signal templates $M^{\B8}_{il}$ and $M^{\hep}_{il}$ use the
standard SK-IV solar neutrino Monte Carlo framework~\cite{PhysRevD.109.092001}:
neutrinos are generated according to the standard solar-model (SSM) flux
spectra, propagated through full detector simulation (Sec.~\ref{sub:Simulation}),
and reconstructed and reduced with the standard SK-IV solar processing chain.

After obtaining unoscillated \B8 and \hep recoil-electron MC samples, we reuse
the standard SK fitting program that constructs the energy-conditioned
solar-angle PDF in Eq.~(\ref{eq:solfit}). Below \SI{17}{MeV}, the program is
run separately for \B8 and \hep, yielding
$s_i^\nu(\cossun)=p^\nu(\cossun\mid E_e\in I_i)$
for $\nu\in\{\B8,\hep\}$. At and above \SI{17}{MeV}, a common angular PDF is
constructed from the combined nominal \B8--\hep MC sample to suppress
fluctuations from the limited \B8 MC statistics in the endpoint tail.

The reconstructed-energy spectrum is then modified,
\[
  f^{\nu,\rm osc}(E_e) = P_\mathrm{surv}^\nu(E_e) f^\nu(E_e)
\]
where $f^\nu(E_e)$ is the recoil-electron energy spectrum per unit total flux
without neutrino oscillation, and
$P_\mathrm{surv}^\nu(E_e)$ is the effective oscillation factor, defined as the ratio of oscillated
and unoscillated reconstructed-energy spectra after including solar and Earth
matter effects, elastic-scattering kinematics, and detector energy resolution.

Finally, multiplying the energy-conditioned solar-angle PDF by the oscillated
recoil-electron spectrum gives the signal templates for \B8 and \hep:

\begin{equation}
  \begin{aligned}
    M^\nu_{il}
    &\approx
    \left[\int_{\underline{\cossun_l}}^{\overline{\cossun_l}}\dif\cossun\,p^\nu(\cossun\mid E_e\in I_i)\right]\\
    &\quad\times\left[\int_{I_i}\dif E_e\,f^{\nu,\mathrm{osc}}(E_e)\right] \\
    &\approx
    p^\nu(\cossun_l\mid E_e\in I_i)\,
    (\overline{\cossun_l}-\underline{\cossun_l})\\
    &\quad\times\int_{I_i}\dif E_e\,f^{\nu,\mathrm{osc}}(E_e).
  \end{aligned}
  \label{eq:SignalPDF}
\end{equation}
Here \(\underline{\cossun_l}\) and \(\overline{\cossun_l}\) are the lower and
upper edges of solar-angle bin \(l\), and \(\cossun_l\) is its center.
The angular integral gives the probability in that bin; multiplying it by
the spectrum integrated over energy bin \(I_i\) gives the expected count per unit total flux.

\begin{figure}[tp]
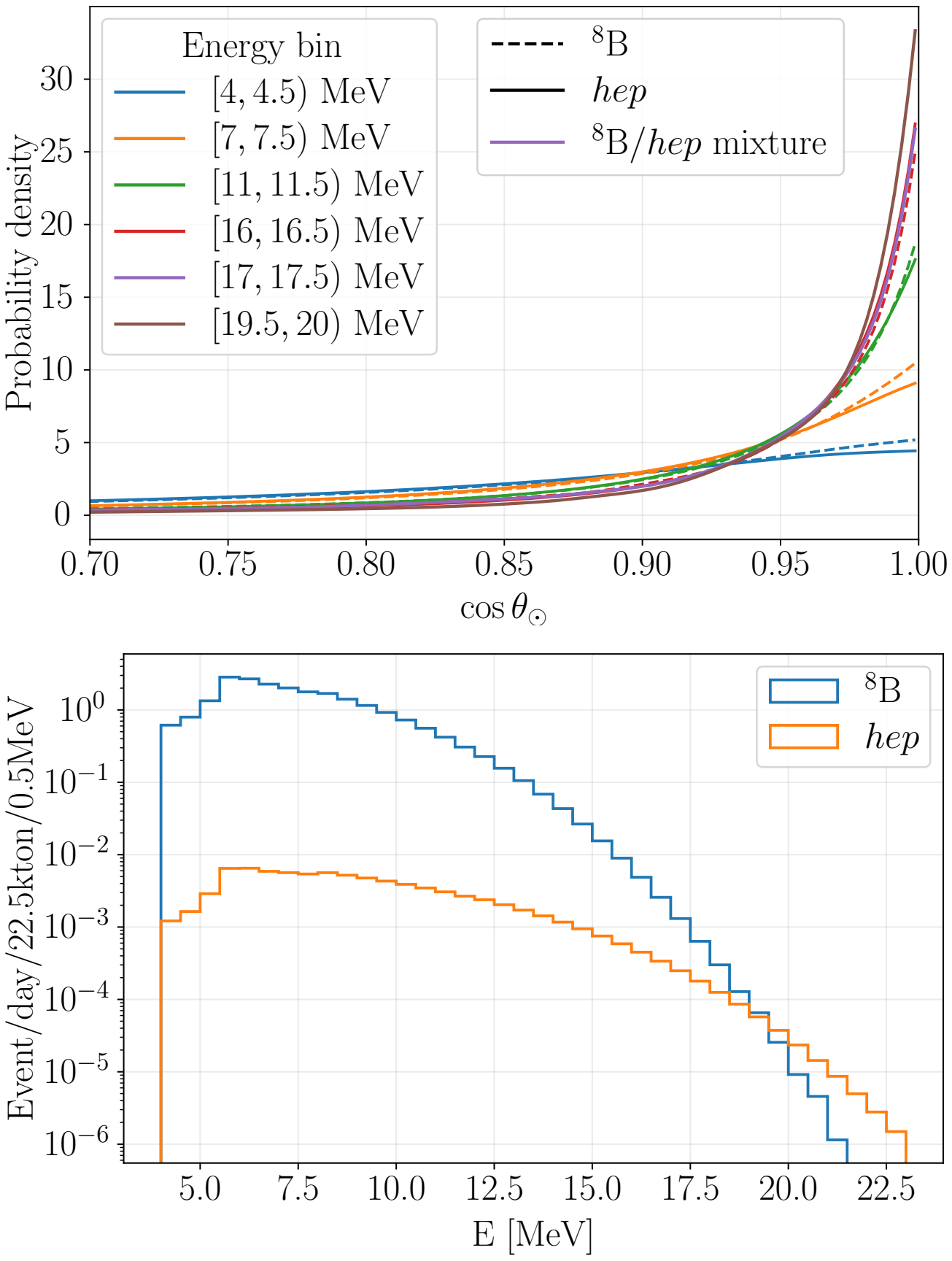

  \centering
  \resizebox{\linewidth}{!}{\renewcommand\sffamily{}\input{figures/prob_preview_0.pgf}}
  \par\smallskip
  \resizebox{\linewidth}{!}{\renewcommand\sffamily{}\input{figures/prob_preview_Espec.pgf}}
  \caption{Inputs to the two-dimensional signal templates for \B8 and \hep neutrinos.
  Top: $E_e$-conditioned solar-angle PDFs $p^\nu(\cossun\mid E_e\in I_i)$ for representative energy bins.
  Bottom: expected recoil-electron spectra, including oscillation effects and signal efficiencies.
  The dip below 6~MeV is due to the reduction efficiency; see Fig.~28 of Ref.~\cite{PhysRevD.109.092001}.
  The expected recoil-electron spectra are normalized at
  $\Phi_{\B8}^{\rm SNO-NC}=\SI{5.25e6}{\flux}$ and
  $\Phi_{hep}^{\rm BP2004}=\SI{7.88e3}{\flux}$, respectively.}
  \label{fig:signalPDF}
\end{figure}

The first approximation in Eq.~(\ref{eq:SignalPDF}) is non-trivial. It requires
the oscillation probability to vary slowly on the scale of the effective
detector response in neutrino energy, including both elastic-scattering
kinematics and detector energy resolution. Details of the construction of
$P_\mathrm{surv}^\nu(E_e)$ and of this approximation are given in the Appendix
(Sec.~\ref{sub:appendix:signalPDF}). The second approximation in Eq.~(\ref{eq:SignalPDF})
can be achieved by using a small bin width in $\cossun$. Figure~\ref{fig:signalPDF}
shows the energy-conditioned solar-angle PDFs and the oscillated recoil-electron
spectra used to build the final signal templates.

\subsection{Background modeling}
\label{sub:background}

The nominal non-solar-neutrino background construction follows the standard
SK solar neutrino analysis and is therefore kept brief here; its angular-shape
uncertainty is described separately in Sec.~\ref{sec:syst}. Full technical
details of the nominal construction can be found in the SK-IV thesis work of
Ref.~\cite{hasegawa2019solar}. In each reconstructed-energy bin $i$, the background is
described by a solar-angle PDF, $p_i^{\mathrm{bg}}(\cos\theta_\odot)$, or equivalently by the
discretized template $b_{il}$ used in Eq.~(\ref{eq:mu_def}), normalized such that
$\sum_l b_{il}=1$. As in the standard SK analysis, the background shape is obtained with a
data-driven procedure rather than from detector simulation.

The absolute background rate is not constrained by an external spectral model.
Instead, the background normalization $B_i$ is allowed to float independently in each energy bin, while $b_{il}$ provides only the normalized angular shape.
Floating $B_i$ independently lets the fit use the strong forward peak of neutrino--electron elastic scattering to separate the solar neutrino signal from the approximately isotropic background, while remaining insensitive to possible mismodeling of the background energy spectrum.

\subsection{Systematic uncertainties}
\label{sec:syst}
Systematic effects are incorporated through Gaussian-constrained nuisance parameters that
deform the two-dimensional signal and background templates. For a signal-related source $X$,
we first define, for each component $\nu\in\{\B8,\hep\}$, the fractional template shifts
\begin{equation}
\epsilon_{X,il}^{\nu,\pm}
=
\frac{M^\nu_{il}(X=X_0\pm \sigma_X)}{M^\nu_{il}(X=X_0)}-1,
\label{eq:systdiff}
\end{equation}
where $X_0$ and $\sigma_X$ are the nominal value and its one-standard-deviation
uncertainty, and $\delta_X\equiv(X-X_0)/\sigma_X$ is the corresponding
dimensionless pull.
Most morphed templates are obtained by changing \(X\) from its nominal value
\(X_0\) to \(X_0\pm\sigma_X\) during MC reduction.
For the \B8 spectrum, energy-scale, and energy-resolution uncertainties, the
shifted reconstructed-energy templates are calculated by numerical convolution
(see details in Appendix~\ref{sub:appendix:convolution})
to avoid imprinting fluctuations from the limited \B8 MC statistics
in the endpoint tail, which is important for the \hep measurement.
The morphed template used in the fit is
\begin{equation}
\begin{aligned}
M^\nu_{il}(\{\delta_X\})&=M^\nu_{il}
\left[1+\sum_X f_{X,il}^{\nu}(\delta_X)\right],\\
f_{X,il}^{\nu}(\delta_X)&=
\begin{cases}
\displaystyle\sum_{k=1}^{5}a_{Xik}^{\nu}\delta_X^k,
  & \substack{X=\text{energy scale}\\\text{or energy resolution}},\\
\delta_X\,\epsilon_{X,il}^{\nu,+},
  & \text{otherwise and }\delta_X\geq0,\\
(-\delta_X)\,\epsilon_{X,il}^{\nu,-},
  & \text{otherwise and }\delta_X<0.
\end{cases}
\end{aligned}
\label{eq:systmorph}
\end{equation}
Here $M^\nu_{il}\equiv M^\nu_{il}(X=X_0)$. For the dominant energy-scale and
energy-resolution systematics, \(f^\nu_{X,il}\) is evaluated at
\(\delta_X=-3,-2.9,\ldots,3\) and fitted separately for \B8 and \hep in every
reconstructed-energy bin. The absence of a constant term constrains each
fifth-order polynomial to pass through \(f^\nu_{X,il}(0)=0\). The other,
subdominant sources use the piecewise-linear branches in
Eq.~(\ref{eq:systmorph}), retaining asymmetric positive and negative responses.

A similar pull formalism is used in SK atmospheric-neutrino oscillation
analyses and is related to the covariance-matrix treatment described by Fogli
et al.~\cite{Super-Kamiokande:2019gzr,Fogli:2002pt}. In this way, the distortion is propagated
coherently across all $E_e$ and $\cossun$ bins. For each detector or physics source $X$, the
MC pipeline varies a single nuisance parameter. It produces a correspondingly deformed 2D
template, so the induced bin-to-bin covariance is retained explicitly in the present
likelihood. In the standard SK oscillation analysis, only the energy scale, energy
resolution, and \B8 spectrum uncertainties are treated in this way. For most other
systematic uncertainties, signal yields were first extracted independently in each energy
bin, and those systematic shifts were then propagated to those bin-by-bin yields. That procedure is
useful for reporting a model-independent spectrum, but it does not preserve the full
correlation structure of the template deformation. For the dedicated \hep spectral fit, we
therefore retain the correlated template treatment already implied by the MC construction.
As a cross-check, we also fitted with independent energy-bin pulls for the
vertex-shift, external-event-cut, trigger, reconstruction-goodness, hit-pattern,
and small-hit-cluster systematics, leaving the other sources unchanged.
The resulting changes in the fitted \B8 and \hep fluxes were negligible compared
with their uncertainties.
The dominant sources of systematic uncertainty are the detector energy scale and energy
resolution, while the remaining sources are subdominant.

\subsubsection{Solar neutrino spectrum uncertainty}
The theoretical \B8 spectral-shape uncertainty is included in the \B8 signal
template~\cite{Winter2006}. The \B8 neutrino spectrum is inferred
kinematically from measurements of the beta spectrum and delayed-alpha
spectrum, whose experimental uncertainties propagate to the neutrino spectral
shape. It is implemented as a
distortion of the reconstructed \B8 energy spectrum, following the standard SK-IV
solar analysis~\cite{PhysRevD.109.092001}, without affecting the solar-angle PDF.
For convenience, a full MC regeneration is not performed for the distorted \B8
spectrum. Instead, numerical convolution including elastic scattering and
energy resolution replaces $M^\nu$ in Eq.~(\ref{eq:systdiff}) to obtain
$\epsilon^{\B8,\pm}_{{\rm \B8\ spec}}$.

No \hep spectral-shape systematic is included in the nominal fit.
Unlike the \ce{^8B} spectrum, a dedicated spectral-shape uncertainty model is
not currently available for \hep neutrinos~\cite{SolarfusionIII}.
As a robustness check, we incorporate $\epsilon^{\hep,\pm}_{hep\ {\rm spec}} = 10 \cdot \epsilon^{\B8,\pm}_{{\rm \B8\ spec}}$.
This study indicates a potentially non-negligible but sub-leading effect on the fitted $\Phi_{hep}$, comparable to the propagated \ce{^8B} spectral-shape effect, without materially changing the final fit result.
Because this deformation is not based on a dedicated theoretical calculation of the \hep spectrum, it is not included in the final systematic uncertainty.

\subsubsection{Energy-scale and energy-resolution systematics}
\label{ssub:energysys}
The largest terms are the absolute energy scale and energy resolution.
Similar to $\epsilon^{\B8,\pm}_{{\rm \B8\ spec}}$, $\epsilon^\nu$ for energy scale and resolution are evaluated by numerical convolution.
For the energy-scale scan, the
convolution is evaluated at
\(\delta_{\rm scale}=-3,-2.9,\ldots,3\) with \(\delta_{\rm resolution}=0\); the energy-resolution scan
is calculated at the corresponding \(\delta_{\rm resolution}\) values with \(\delta_{\rm scale}=0\).
The numerical convolution is performed separately for \B8 and \hep in each
reconstructed-energy bin. The resulting signal-template shift and its
polynomial representation are
\begin{equation}
f^\nu_{X,il}(\delta_X)
=f^\nu_{X,i}(\delta_X)
\equiv\sum_{k=1}^{5}a_{Xik}^\nu\delta_X^k
\label{eq:energy-systematic-response}
\end{equation}
The equality \(f^\nu_{X,il}=f^\nu_{X,i}\) means that these template shifts
are independent of the solar-angle bin \(l\). Each point on the
right-hand side is calculated from the numerical convolution. A polynomial is fitted
to these points and used for \(f^\nu_{X,i}\) in the likelihood.
Polynomial orders are compared using the Akaike information criterion (AIC) for each template. Because the preferred order varied among energy bins and template families, a common fifth-order polynomial is adopted for simplicity while providing enough numerical precision.

Energy-scale and energy-resolution shifts significantly distort the high-energy tail of the \B8 spectrum and therefore have the largest impact
on the \B8--\hep separation.
Figure~\ref{fig:energysys-combined} illustrates how these two sources impact the \hep
measurement: positive shifts of the energy scale or resolution increase the
expected \B8 rate in the endpoint region more strongly than they change the
lower-energy \B8 spectrum or the \hep spectrum. Because $\Phi_{\B8}$ is mainly
driven by the lower-energy data, this distortion results in higher expected
\B8 counts at the endpoint and pushes the fitted $\Phi_{hep}$ downward.

\begin{figure}[tp]
  \centering
  \subfloat[Fractional signal-template shifts at $\delta_X=\pm1$ as functions
  of reconstructed energy.\label{fig:energysys}]{\resizebox{\linewidth}{!}{\renewcommand\sffamily{}\input{figures/prob_preview_1.pgf}}}
  \par\smallskip
  \subfloat[$f^\nu_{X,il}(\delta_X)$ scan points and polynomial fits in the
  reconstructed-energy interval \SIrange{17}{17.5}{MeV}.\label{fig:energysys-poly}]{\resizebox{\linewidth}{!}{\renewcommand\sffamily{}\input{figures/prob_preview_energy_systematics_17_17p5.pgf}}}
  \caption{Fractional shifts of the \B8 and \hep signal templates induced by
  the energy-scale and energy-resolution systematic uncertainties. In (a), the
  plotted quantity is $+\epsilon^+$ for a positive pull and $-\epsilon^-$ for a
  negative pull, so positive values correspond to increased expected counts.
  In (b), each point is the fractional signal-template shift calculated from
  the numerical convolution at one scanned value of $\delta_X$. The curves are
  fifth-order polynomial fits to filled circles ($|\delta|\leq3$) mentioned in \eqref{eq:energy-systematic-response}, providing the template shifts used in the likelihood.
  Open diamonds ($3<|\delta|\leq5$) confirm that the polynomial extrapolates well.}
  \label{fig:energysys-combined}
\end{figure}

\subsubsection{Oscillation-parameter uncertainties}
The solar neutrino survival probability depends primarily on $\sin^2\theta_{12}$ and
$\Delta m^2_{21}$.
Their uncertainties are taken from the JUNO measurement,
$\sin^2\theta_{12}=0.3092\pm0.0087$ and
$\Delta m^2_{21}=(7.50\pm0.12)\times10^{-5}\,\mathrm{eV}^2$~\cite{JUNO:2511.14593}. The dependence on $\sin^2\theta_{13}$ is negligible in this analysis and is therefore fixed.
$\epsilon^\pm$ for the
oscillation parameters is also evaluated by rerunning the signal-template pipeline
with shifted values of $\ssolar$ and $\msolar$.

\subsubsection{Angular-resolution systematic}
\label{ssub:angularsys}
The angular-resolution uncertainty is distinct from the energy-only detector
and reduction uncertainties discussed below because it deforms the conditional
solar-angle PDF while leaving the reconstructed-energy spectrum fixed. Its
fractional template shift is evaluated directly from the nominal and shifted
two-dimensional templates using Eq.~(\ref{eq:systdiff}). Because each angular
PDF is normalized within its reconstructed-energy bin, this response
redistributes events among solar-angle bins without changing the energy-bin
total.
Below \SI{17}{MeV}, the \B8 and \hep angular PDFs and their shifted responses
are evaluated separately. At and above \SI{17}{MeV}, the angular PDF is
constructed from the combined nominal \B8--\hep MC sample because the separate
\B8 tail has limited MC statistics.

The angular-resolution uncertainty is determined from the data--MC difference
in the 68\% containment angle between the known LINAC beam direction and the
reconstructed electron direction~\cite{hasegawa2019solar,PhysRevD.109.092001}.
Reconstructed directions in the solar MC are shifted by this difference, and
the energy-conditioned angular PDFs are rebuilt.

\subsubsection{Other detector-related systematics}
\label{ssub:detectorsys}
The \B8 spectral-shape, energy-response, and oscillation-parameter
uncertainties act on the incident neutrino spectrum or on the convolution used
to predict the reconstructed recoil-electron spectrum, while the angular
resolution deforms the conditional solar-angle PDF. The remaining detector and
reduction uncertainties act on reconstructed-event selection and modify only
the selected energy spectrum. At that stage the selection response to an
electron does not depend on whether the parent neutrino was from \B8 or \hep.
We therefore estimate these responses from the pooled nominal \B8--\hep MC
sample rather than from the two components separately. The selected count in
energy bin \(i\) of this nominal sample is
\begin{equation}
\begin{aligned}
C_i^{\rm mix}(X)=\sum_l\Bigl[&
\Phi_{\B8}^{\rm SNO-NC}M^{\B8}_{il}(X)\\
&+\Phi_{hep}^{\rm BP2004}M^{\hep}_{il}(X)\Bigr],
\end{aligned}
\label{eq:common-event-count}
\end{equation}
and the common fractional response is
\begin{equation}
\begin{aligned}
\epsilon_{X,i}^{{\rm evt},\pm}
&=\frac{C_i^{\rm mix}(X_0\pm\sigma_X)}{C_i^{\rm mix}(X_0)}-1,\\
\epsilon_{X,il}^{\B8,\pm}
&=\epsilon_{X,il}^{\hep,\pm}
=\epsilon_{X,i}^{{\rm evt},\pm}.
\end{aligned}
\label{eq:common-event-systematics}
\end{equation}
The common response is therefore weighted by the expected selected-event
counts in the nominal mixture and is independent of solar-angle bin \(l\).

These uncertainties are evaluated with the calibration and simulation
procedures established for the SK-IV solar analysis~\cite{hasegawa2019solar,PhysRevD.109.092001}.
The nominal trigger efficiency near threshold is evaluated with time-dependent
MC. Its systematic response is obtained from the data--MC difference in the
Ni-calibration trigger efficiency, averaged over nine source positions with
weights proportional to the fiducial volume represented by each position. For
the reconstruction-goodness and hit-pattern cuts, the surviving fractions
before and after each cut are measured in LINAC data and MC; their difference
is propagated as an energy-dependent efficiency correction.

The remaining selection effects use calibration samples appropriate to their
detector location or reconstructed variables~\cite{nakano2016b8,hasegawa2019solar}.
The small-hit-cluster efficiency is compared between DT data and MC near the
ID wall. For the external-event cut, the reconstructed direction and vertex
are shifted by their calibration uncertainties, the wall-distance variable is
recalculated, and the cut is reapplied. The vertex-shift uncertainty is
obtained from the position-dependent displacement between the reconstructed
and known Ni-Cf source positions; the measured displacement is applied to the
solar MC before reapplying the fiducial-volume selection. In each case, the
change in the selected mixed template gives the \(\pm1\sigma\) response in
Eq.~(\ref{eq:common-event-systematics}).

Three additional uncertainties multiply the total signal rate without
modifying the reconstructed recoil-electron spectrum. The elastic-scattering
cross-section uncertainty is \(0.2\%\)~\cite{PhysRevD.109.092001}. The
\(0.1\%\) livetime uncertainty accounts for timing gaps at subrun boundaries.
The \(0.2\%\) spallation-cut uncertainty is obtained from the difference in cut
deadtime between random-data samples and MC, including its position and time
dependence~\cite{nakano2016b8,hasegawa2019solar}. Because these effects are
independent and multiply both signal components in the same way, they are
represented by one common signal-rate pull, \(\delta_{\rm rate}\), whose
template shifts in Eq.~(\ref{eq:systmorph}) are
\begin{equation}
\begin{aligned}
\epsilon_{{\rm rate},il}^{\B8,\pm}
&=\epsilon_{{\rm rate},il}^{\hep,\pm}\\
&=\pm\sqrt{(0.2\%)^2+(0.1\%)^2+(0.2\%)^2}\\
&=\pm0.3\%.
\end{aligned}
\label{eq:common-rate-systematic}
\end{equation}

\subsubsection{Background-shape systematic}
Since the background count $B_i$ is allowed to float independently in each energy
bin, only the uncertainty in the solar-angle shape is introduced explicitly.
In the present fit, an alternative background PDF \(b'_{il}\) is constructed
with a flat-azimuth procedure~\cite{nakano2016b8,hasegawa2019solar}, and its
difference from the nominal model is used as the systematic deformation,
\begin{equation}
b_{il}(\delta_{\mathrm{bg}})
=
b_{il}+\delta_{\mathrm{bg}}\left(b'_{il}-b_{il}\right).
\label{eq:bkgmorph}
\end{equation}
This two-template variation does not reproduce the full background-shape
uncertainty treatment of the current standard SK
analysis~\cite{PhysRevD.109.092001}, which propagates
the angular-fit uncertainties and checks them with scrambled data. It is an
approximate treatment in this analysis; its effect on \(\Phi_{hep}\) is
subdominant, as shown in Fig.~\ref{fig:systsummary}.

\subsection{Choice of fit bins}
\label{sub:MLE}
The fit region is chosen as $E_e\in[4,23]$~MeV with 0.5~MeV-wide energy bins.
For the \hep analysis, narrow energy bins above 16~MeV are advantageous because the
background spectrum and the \hep-to-\B8 ratio change most rapidly near the
endpoint. Extending the fit above 20~MeV also improves the use of the \hep
spectral tail. At the same time, the computational workload for generating the
signal templates, as well as the number of free background normalizations
$B_i$, grows with the number of energy bins, so the bins cannot be made
arbitrarily narrow. Guided by toy-MC studies, AIC
comparisons on data, and dedicated tests of alternative bin choices, the range $[4,23]$~MeV with
0.5~MeV bins was adopted. Repeating the fit with alternative energy-bin choices shows no
significant bias; the shifts observed in real data are consistent with
statistical fluctuations and pass the Barlow check~\cite{Barlow:2002yb}. We
therefore do not assign an additional systematic uncertainty associated with
the choice of bins. The
solar-angle variable $\cossun$ is divided into 800 uniform bins on $[-1,1]$.

\subsection{Frequentist profile-likelihood fit} \label{sub:fitter}

After determining the likelihood formula in Eq.~(\ref{eq:likelihood}) and all
input parameters, we minimize the equivalent negative log-likelihood,
\(\chi^2\):
\begin{equation}
\label{eq:nll}
\begin{aligned}
\chi^2 &= -2\ln\mathcal{L}\\
&=2\sum_{i,l}\left[\mu_{il}-O_{il}+O_{il}\ln\!\left(\frac{O_{il}}{\mu_{il}}\right)\right]\\
&\quad+ \sum_X \delta_X^2 \;,
\end{aligned}
\end{equation}
with the convention that the $O_{il}\ln(O_{il}/\mu_{il})$ term vanishes when $O_{il}=0$.

The numerical minimization is organized in two nested stages. For fixed
systematic pulls \(\{\delta_X\}\), the Poisson expectation $\mu_{il}$ is linear in
$\Phi_{\B8}$, $\Phi_{hep}$, and $B_i$, so their conditional maximization is
carried out with a Poisson generalized linear model (GLM) with identity link.
An outer L-BFGS-B bounded quasi-Newton optimizer then updates the
systematic pulls and repeatedly calls the GLM step to obtain the profiled minimum
$\chi^2(\{\delta_X\})$, yielding best-fit $\{\delta_X^0\}$.

In the final inference, $\Phi_{hep}$ is the
parameter of interest, while $\Phi_{\B8}$, $\{B_i\}$, and all pull parameters are treated as
profiled nuisance parameters.
The reported \hep result is extracted from the one-dimensional profile curve
$\Delta\chi^2(\Phi_{hep}) = \chi^2(\Phi_{hep}) - \min_{\Phi_{hep}} \chi^2(\Phi_{hep})$.
We evaluate the profiled $\chi^2$ on a grid starting from the physical
boundary at $\Phi_{hep}=0$, then fit the scan points with a fourth-order
polynomial. The minimum of this smoothed curve defines the best-fit value. The
intersections at $\Delta\chi^2=1$, using the Wilks/Wald asymptotic
relation~\cite{cowan_asymptotic_2011}, are used only to decompose the total
uncertainty into statistical and systematic contributions. The reported
68.3\% confidence bounds are instead obtained with the Feldman--Cousins
construction in Sec.~\ref{sub:feldman_cousins}. The one-sided 90\% C.L. upper
limit uses the asymptotic criterion \(\Delta\chi^2=1.64\), whose validity at
the upper-limit crossing is checked with the same toy ensembles. Additional
implementation details are given in Appendix~\ref{sub:appendix:fitter}.

The statistical uncertainty is taken from the GLM covariance matrix evaluated at the global
minimum of the profiled fit. The systematic contribution is then obtained by quadratic
subtraction from the total uncertainty,
\[
\sigma^{\pm}_{\mathrm{syst}} =
\sqrt{\left(\sigma^{\pm}_{\mathrm{tot}}\right)^2 - \left(\sigma_{\mathrm{stat}}\right)^2}.
\]

To evaluate the effect of a single systematic source $X$, we vary only that
pull by an amount in $[-1,1]$ around its best-fit value while fixing the other
nuisance pulls at their best-fit values $\{\delta_X^0\}$, and obtain
$\Phi_{\B8}$, $\Phi_{hep}$, and $B_i$ from the GLM. For compact notation, the scan
variable in the expressions below denotes this offset from the best-fit point.
The corresponding lower and upper shifts are then defined by the distance to
the global \hep best-fit value,
\[
\begin{aligned}
\sigma_X^- &= \Phi_{hep}^{\mathrm{best}}-\min_{\delta_X\in[-1,0]} \Phi_{hep}(\delta_X),\\
\sigma_X^+ &= \max_{\delta_X\in[0,1]} \Phi_{hep}(\delta_X)-\Phi_{hep}^{\mathrm{best}}.
\end{aligned}
\]

\subsection{Feldman--Cousins confidence interval}
\label{sub:feldman_cousins}

The physical boundary at $\Phi_{hep}=0$ can invalidate the asymptotic
likelihood-ratio distribution at small $\Phi_{hep}$. We therefore construct a
Feldman--Cousins confidence interval using toy MC~\cite{FeldmanCousins:1998}.
Let
\begin{equation}
  \boldsymbol\theta=(\Phi_{\B8},\{B_i\},\boldsymbol\delta)
  \label{eq:fc_nuisance_vector}
\end{equation}
collect the nuisance parameters, including the profiled \B8 flux, background
rates, and systematic pulls. For each tested absolute flux $\Phi_{hep}$, the observed data are first fitted at that
fixed value,
\begin{equation}
  \hat{\hat{\boldsymbol\theta}}(\Phi_{hep})
  =\arg\min_{\boldsymbol\theta}
  \chi^2_{\rm data}(\Phi_{hep},\boldsymbol\theta).
  \label{eq:fc_profile_point}
\end{equation}
This plug-in treatment of nuisance parameters is commonly described as profile
construction or parametric bootstrap and has a long history in confidence intervals with nuisance
parameters~\cite{Cranmer:2003vu,Cranmer:2005hi,Punzi:2005xn,
CousinsWasserman:2024}.

The construction used here resamples the full experiment. The analysis-bin
counts and the subsidiary measurements that determine the calibration
constants are generated as
\begin{align}
  O^\ast_{il}&\sim {\rm Poisson}\!\left[
    \mu_{il}(\Phi_{hep},\hat{\hat{\boldsymbol\theta}})
  \right], \notag\\
  a_X^\ast&\sim {\cal N}\!\left(
    \hat{\hat\delta}_X(\Phi_{hep}),1
  \right),
  \label{eq:fc_toy_generation}
\end{align}
where $a_X^\ast$ is the toy observation of the subsidiary calibration experiment for pull
$\delta_X$. Each toy is then fitted with
\begin{equation}
  \begin{aligned}
  \chi^2_\ast(\Phi_{hep},\boldsymbol\theta)&=
  2\sum_{il}\left[
    \mu_{il}-O^\ast_{il}
    +O^\ast_{il}\ln\!\frac{O^\ast_{il}}{\mu_{il}}
  \right]\\
  &\quad+\sum_X(\delta_X-a_X^\ast)^2,
  \end{aligned}
  \label{eq:fc_shifted_pull_chi2}
\end{equation}
where the nominal pull penalty $\delta_X^2$ is replaced by the fluctuated
subsidiary-experiment constraint $(\delta_X-a_X^\ast)^2$.
The profiled likelihood ratio is used as ordering statistic,
\begin{equation}
  t(\Phi_{hep})=
  \chi^2_\ast(\Phi_{hep},\hat{\hat{\boldsymbol\theta}}_\ast)
  -\chi^2_\ast(\hat\Phi_{hep,\ast},\hat{\boldsymbol\theta}_\ast).
  \label{eq:fc_t_stat}
\end{equation}

We generate 5,000 pseudoexperiments at each of 14 tested fluxes.
At each point the empirical 68.3\% quantile of $t(\Phi_{hep})$ defines the
critical value.

\subsection{Bayesian analysis}
\label{sub:bayesian}

The same likelihood is also implemented as a probabilistic model in PyMC, a
Python framework for Bayesian inference~\cite{pymc_2023}. Posterior samples are
obtained with the No-U-Turn Sampler (NUTS), an adaptive Hamiltonian Monte Carlo
algorithm that uses gradients to explore the posterior without requiring a
fixed trajectory length~\cite{Hoffman:2014nuts}.
For the SK-IV-only posterior, $\Phi_{\B8}$ and $\Phi_{hep}$ use non-negative flat
priors, while the nuisance
parameters retain the same Gaussian pull priors used in the frequentist fit.
For the SK-IV+SNO Bayesian combination, the published SNO posterior for
$\Phi_{hep}$, marginalized over the other SNO fit parameters and extracted
from Fig.~4 of Ref.~\cite{PhysRevD.102.062006}, is used as the $\Phi_{hep}$
prior in the SK-IV analysis. The $\Phi_{\B8}$ prior is left
unchanged because the joint SNO
$(\Phi_{\B8},\Phi_{hep})$ posterior needed to retain their
correlation is not provided.

For each prior choice, five independent posterior-sampling runs are used as a
stability check. Each run uses four chains with \(10^5\) post-tuning draws per
chain after \(10^4\) tuning (burn-in) draws, giving \(2\times10^6\) retained
samples for each prior. Tuning draws are discarded,
and the credible intervals and one-sided upper limits are then obtained
from the marginal \(\Phi_{hep}\) posterior. We monitor divergent transitions, which
are NUTS/HMC trajectory integration failures caused by excessive numerical
error in the simulated Hamiltonian dynamics~\cite{Betancourt:2016divergences}.
For the inter-chain convergence check, we require the split-chain Gelman--Rubin
diagnostic to satisfy \(\hat{R}<1.01\)~\cite{Gelman:1992rhat,Vehtari:2021rhat}.

\section{Results}\label{sec:results}
\begin{figure}[tp]
  \centering
  \resizebox{\linewidth}{!}{\renewcommand\sffamily{}\input{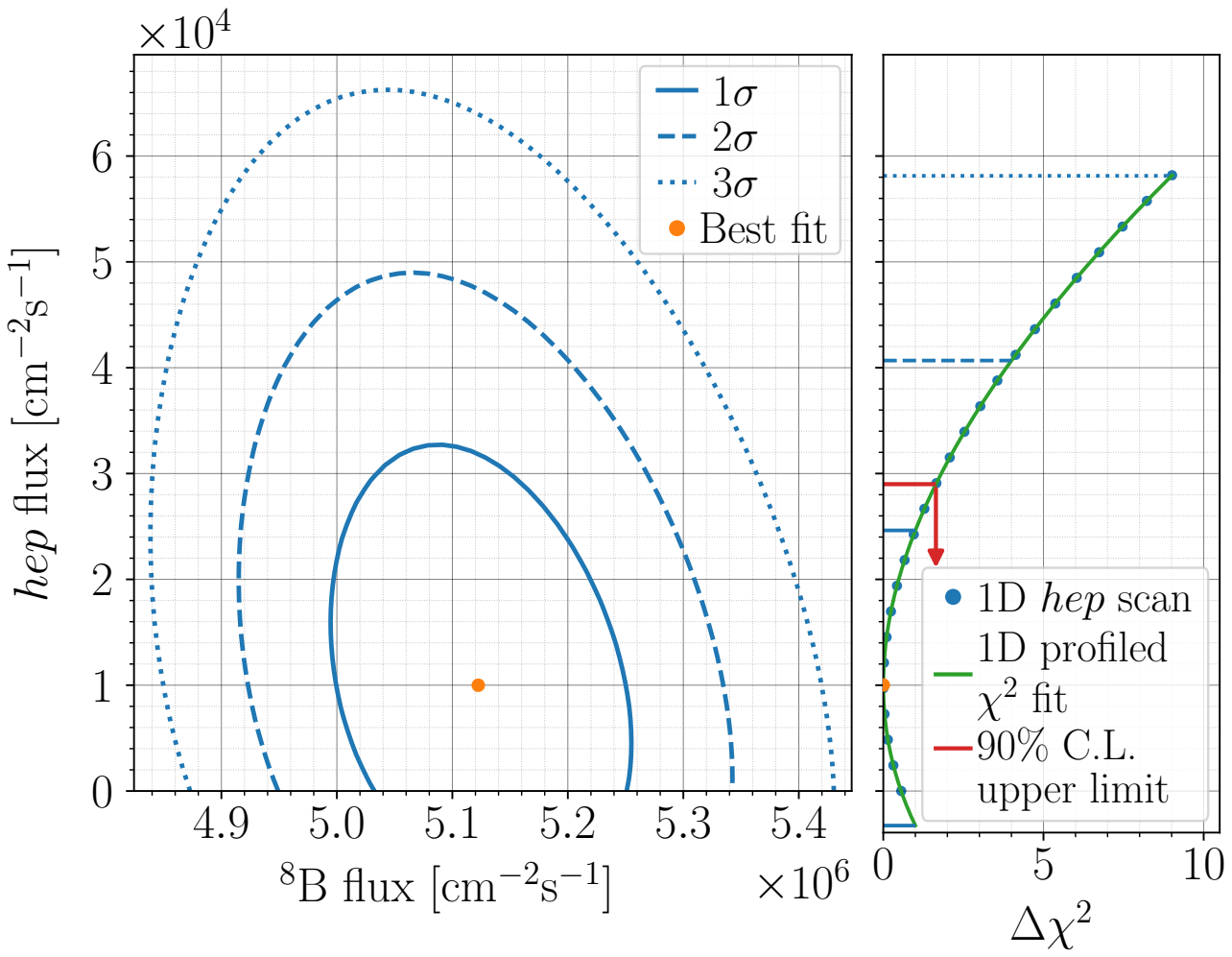}}
  \caption{Frequentist profile-likelihood result. The left panel shows $\Delta\chi^2(\Phi_{\B8},\Phi_{hep})$ contours; the solid, dashed, and dotted blue curves correspond to 1, 2, and 3$\sigma$ for two parameters ($\Delta\chi^2=2.30, 6.18,$ and 11.83). The right panel shows the one-dimensional \hep profile. Scan points are fitted with a fourth-order polynomial. The asymptotic $1\sigma$ interval is read from $\Delta\chi^2=1$, and the one-sided 90\% C.L. \hep upper limit from $\Delta\chi^2=1.64$.}
  \label{fig:profile}
\end{figure}

Figure~\ref{fig:profile} shows the two-dimensional profile-likelihood contour in
$(\Phi_{\B8},\Phi_{hep})$ and the one-dimensional profile scan in
$\Phi_{hep}$. The asymptotic profile-likelihood decomposition at the minimum is
\begin{align}
\Phi_{hep} &= \SI{10(9)(12:10)e3}{\flux} \notag \\
&= \SI{10(15:13)e3}{\flux}.
\end{align}

\begin{figure}[tp]
  \centering
  \resizebox{\linewidth}{!}{\renewcommand\sffamily{}\input{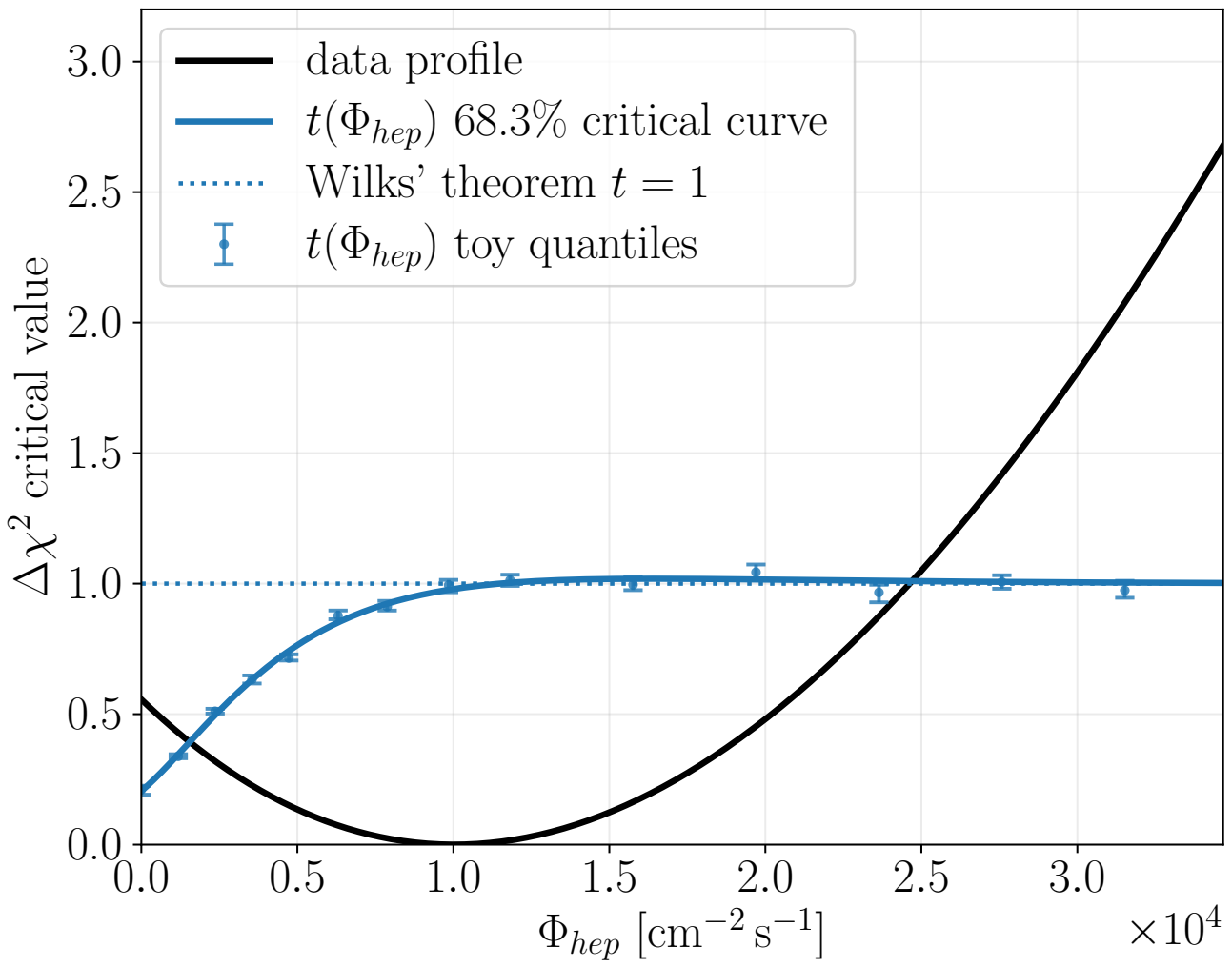}}
  \caption{Feldman--Cousins critical values for the two-sided statistic
  $t(\Phi_{hep})$. The black curve is the observed profile. Each blue point
  is the empirical 68.3\% quantile from 5,000 toys; its error bar is the
  distribution-free 68.3\% confidence interval obtained
  from binomial order statistics. The solid blue curve is the fit in
  Eq.~\eqref{eq:fc_critical_curve}, and the
  dotted line shows the $t=1$ prediction from Wilks' theorem.}
  \label{fig:fc_profile_scan}
\end{figure}

For the Feldman--Cousins result, the critical values are fitted with a cubic
B\'ezier curve constrained by the asymptotic condition
$\lim_{\Phi_{hep}\to\infty}c_t(\Phi_{hep})=1$:
\begin{equation}
  \begin{aligned}
    u(\Phi_{hep})&=1-\exp(-r\Phi_{hep}),\quad \Phi_{hep}\geqslant0,\\
    c_t(\Phi_{hep})&=
    c_0(1-u)^3+3c_1u(1-u)^2\\
    &\quad+3c_2u^2(1-u)+u^3.
  \end{aligned}
  \label{eq:fc_critical_curve}
\end{equation}
The four fitted parameters $c_0,c_1,c_2,r$ are non-negative and have no direct
physical interpretation. This phenomenological form was chosen to describe the
smooth boundary transition while remaining non-negative and using as few free
parameters as supported by the toy quantiles; candidate forms were compared by
their goodness of fit and AIC. Because $u\to1$ at large flux, the fixed
coefficient of $u^3$ enforces the value $t=1$ predicted by Wilks' theorem.
The Feldman--Cousins method described in
Sec.~\ref{sub:feldman_cousins} is shown in Fig.~\ref{fig:fc_profile_scan}. The
data-profile--critical-curve crossings give
\(\Phi_{hep}=\SI{10(15:8)e3}{\flux}\), or
\(\Phi_{hep}\in[2,25]\times10^3\,\si{\flux}\), at 68.3\% confidence. No significant
violation of Wilks' theorem is resolved above
$\Phi_{hep}\simeq\SI{15e3}{\flux}$. The
\(\Delta\chi^2=1.64\) crossing gives
\(\Phi_{hep}<\SI{29e3}{\flux}\), which lies in this regime.
At $\Phi_{hep}=0$, the observed value $t(0)=\Delta\chi^2(0)=0.56$ is at the 78th
percentile of the $t(0)$ distribution, corresponding to a Feldman--Cousins
upper-tail p-value $p=0.22$. This corresponds to
\(Z=0.8\sigma\) under a one-sided Gaussian convention, or
\(1.2\sigma\) under a two-sided Gaussian convention for the same p-value.

\begin{figure}[tp]
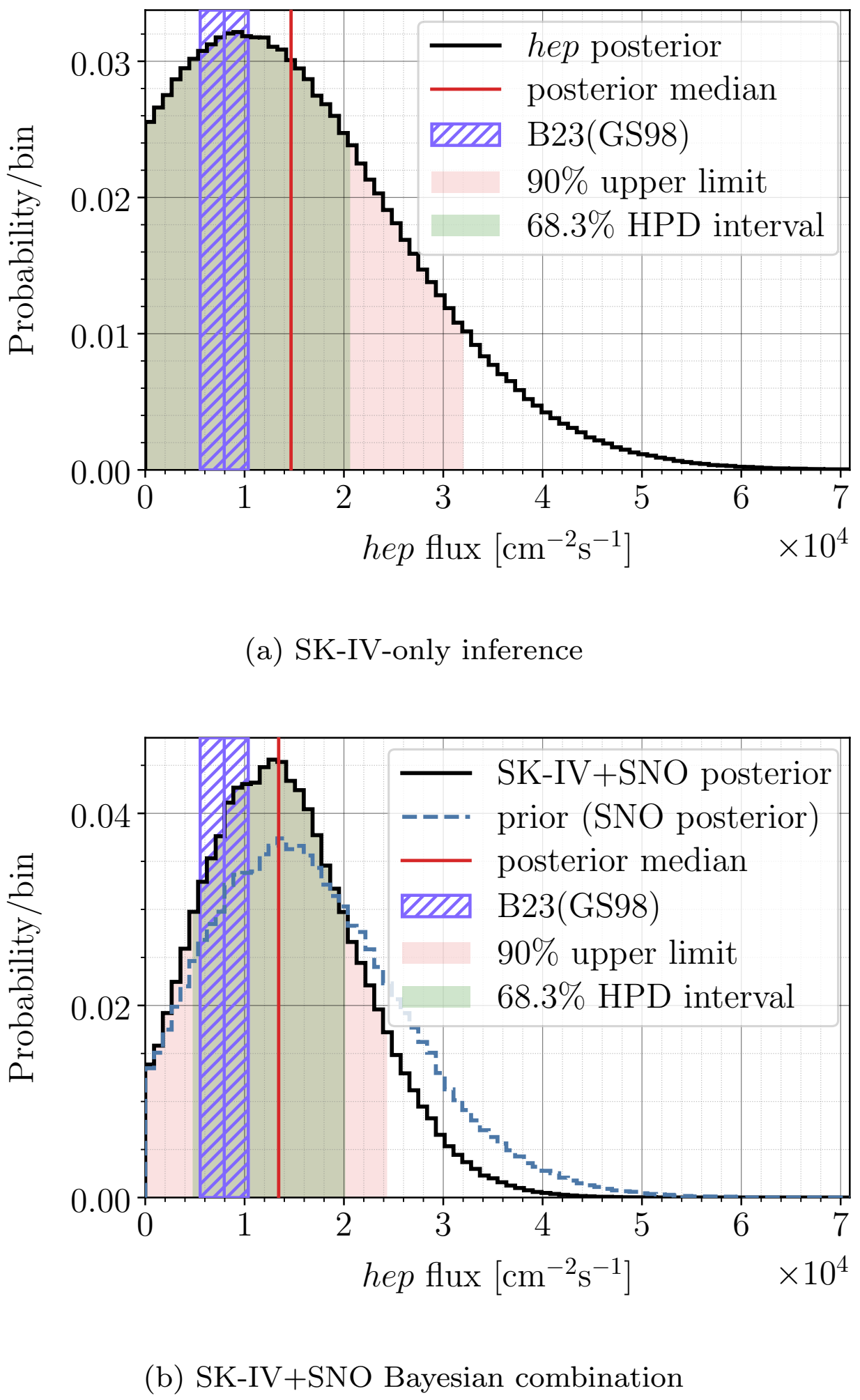

  \centering
  \subfloat[SK-IV-only inference\label{fig:bayesposterior_skiv}]{\resizebox{\linewidth}{!}{\renewcommand\sffamily{}\input{figures/posterior.pgf}}}
  \par\smallskip
  \subfloat[SK-IV+SNO Bayesian combination\label{fig:bayesposterior_snoprior}]{\resizebox{\linewidth}{!}{\renewcommand\sffamily{}\input{figures/posterior_snoprior.pgf}}}
  \caption{Marginalized Bayesian posterior distributions of $\Phi_{hep}$. The green
  bands show the 68.3\% HPD credible intervals, and the pink bands extend
  from zero to the one-sided 90\% credible upper limits. The red vertical
  lines mark the posterior medians, and the hatched bands show the
  B23(GS98) standard-solar-model prediction. In panel (b), the blue dashed
  step histogram shows the SNO \hep posterior~\cite{PhysRevD.102.062006} used as the prior for the
  SK-IV+SNO combination.}
  \label{fig:bayesposterior}
\end{figure}

For the Bayesian analysis, no divergent transitions occur in the SK-IV-only
sample, while the SK-IV+SNO sample has 452 divergences among
$2\times10^6$ retained draws (0.023\%). The largest rank-normalized $\hat{R}$
for the two flux parameters is 1.000015 for SK-IV alone and 1.000007 for
SK-IV+SNO; their bulk effective sample sizes are all above
$1.6\times10^6$. The five four-chain runs are combined for each prior choice, as shown in
Fig.~\ref{fig:bayesposterior}.

For SK-IV alone, the 68.3\% highest-posterior-density (HPD) credible interval is
\(\Phi_{hep}\in[0,21]\times10^3\,\si{\flux}\), and the one-sided 90\% credible
upper limit is \(\Phi_{hep}<\SI{32e3}{\flux}\). For the SK-IV+SNO combination,
the HPD interval becomes
\(\Phi_{hep}\in[4.8,20]\times10^3\,\si{\flux}\), with
\(\Phi_{hep}<\SI{24e3}{\flux}\) at 90\% credibility. The combination reduces the
posterior upper tail, while both Bayesian variants remain compatible with the
frequentist SK-IV result. The corresponding central two-sided (equal-tail)
68.3\% intervals are \([5,28]\times10^3\,\si{\flux}\) and
\([6,22]\times10^3\,\si{\flux}\), respectively. For comparison, the three-phase
SNO analysis reported the Bayesian 68.3\% HPD credible interval
\(\Phi_{hep}\in[5.1,23]\times10^3\,\si{\flux}\)~\cite{PhysRevD.102.062006}; the
SK-IV-only HPD interval is broader, while the SK-IV+SNO combination gives a
narrower interval.

\begin{figure}[tp]
  \centering
  \resizebox{\linewidth}{!}{\renewcommand\sffamily{}\input{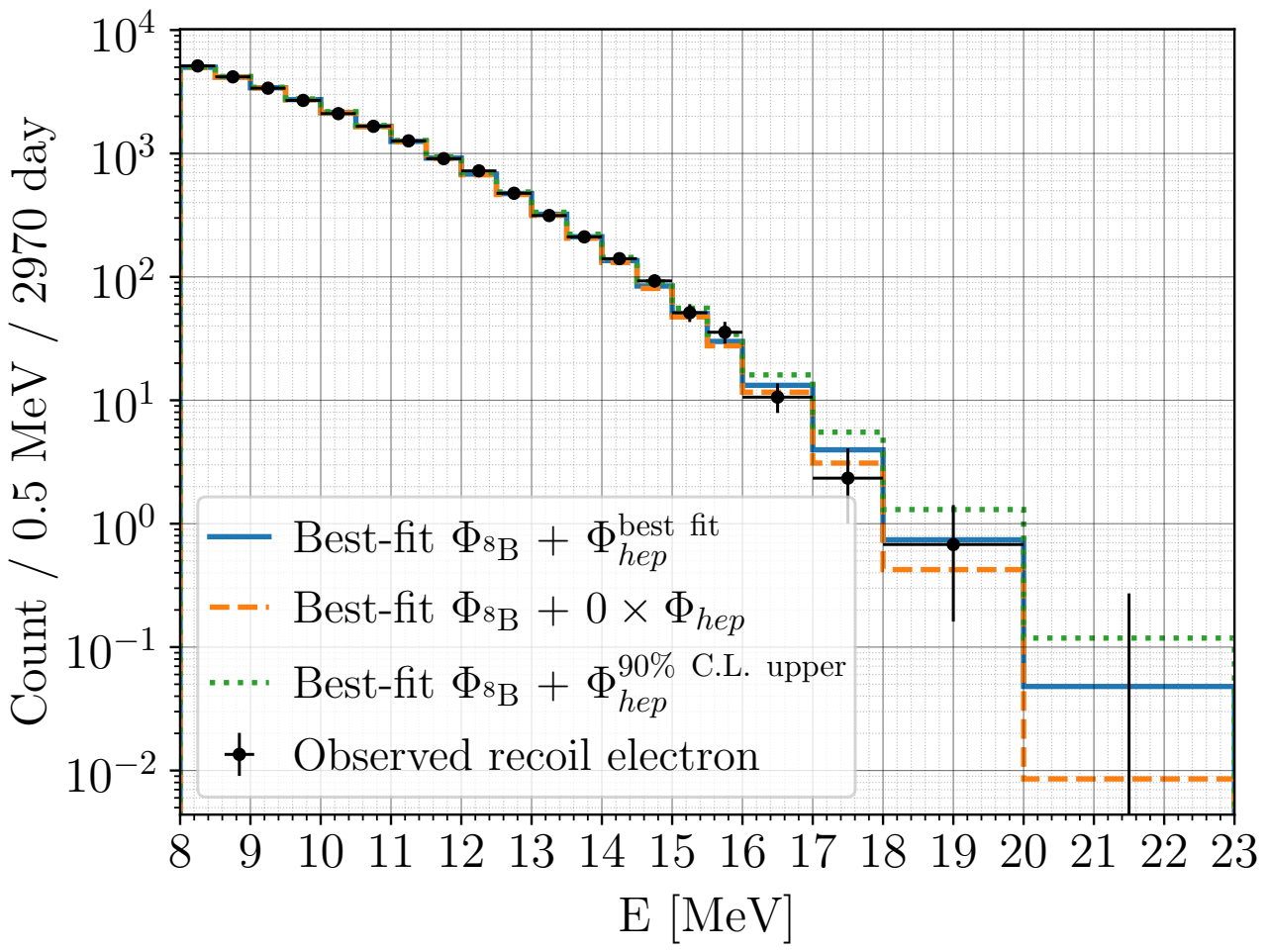}}
  \caption{Expected and measured reconstructed recoil-electron total-energy spectrum. The value
  and uncertainty of each data point are the number of observed recoil-electron
  signal events and its statistical uncertainty in the corresponding energy bin,
  obtained from a solar-angle fit. Oscillation effects and signal efficiencies
  are included in the expected spectra. The [20,23] MeV energy bin yields zero
  events.}
  \label{fig:Espec}
\end{figure}

Figure~\ref{fig:Espec} shows the measured recoil-electron energy spectrum,
together with expected spectra evaluated at the best-fit \B8 flux and
$\Phi_{hep}=0$, the best-fit $\Phi_{hep}$, and the 90\% C.L. upper limit.
In each energy bin, a separate solar-angle fit is performed to extract the
recoil-electron signal count without using constraints from the energy spectrum.
The per-energy-bin signal extraction differs from the 2D fit used to measure the \hep flux. No statistically
significant \hep excess is observed. The corresponding one-sided upper limit is

\begin{equation}
  \Phi_{hep} < \SI{29E3}{\flux} \quad (90\%~\mathrm{C.L.})\,,
  \label{eq:hepupper}
\end{equation}

\begin{figure}[tp]
  \centering
  \resizebox{\linewidth}{!}{\renewcommand\sffamily{}\input{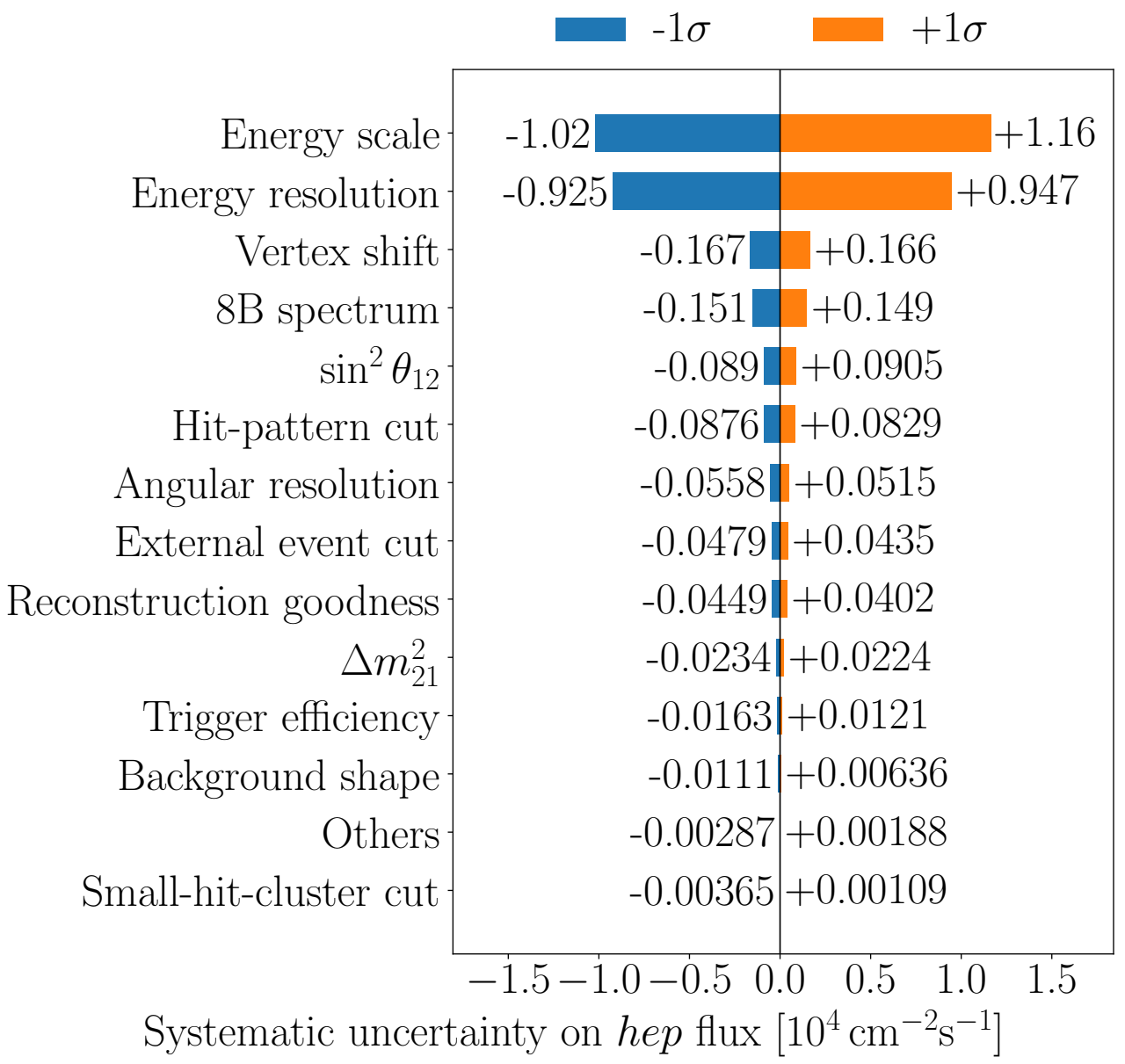}}
  \caption{Individual systematic contributions to the fitted $\Phi_{hep}$. The
  bars show the shifts obtained from controlled
  one-source pull scans around the global best-fit point.}
  \label{fig:systsummary}
\end{figure}

\begin{figure}[tp]
  \centering
  \resizebox{\linewidth}{!}{\renewcommand\sffamily{}\input{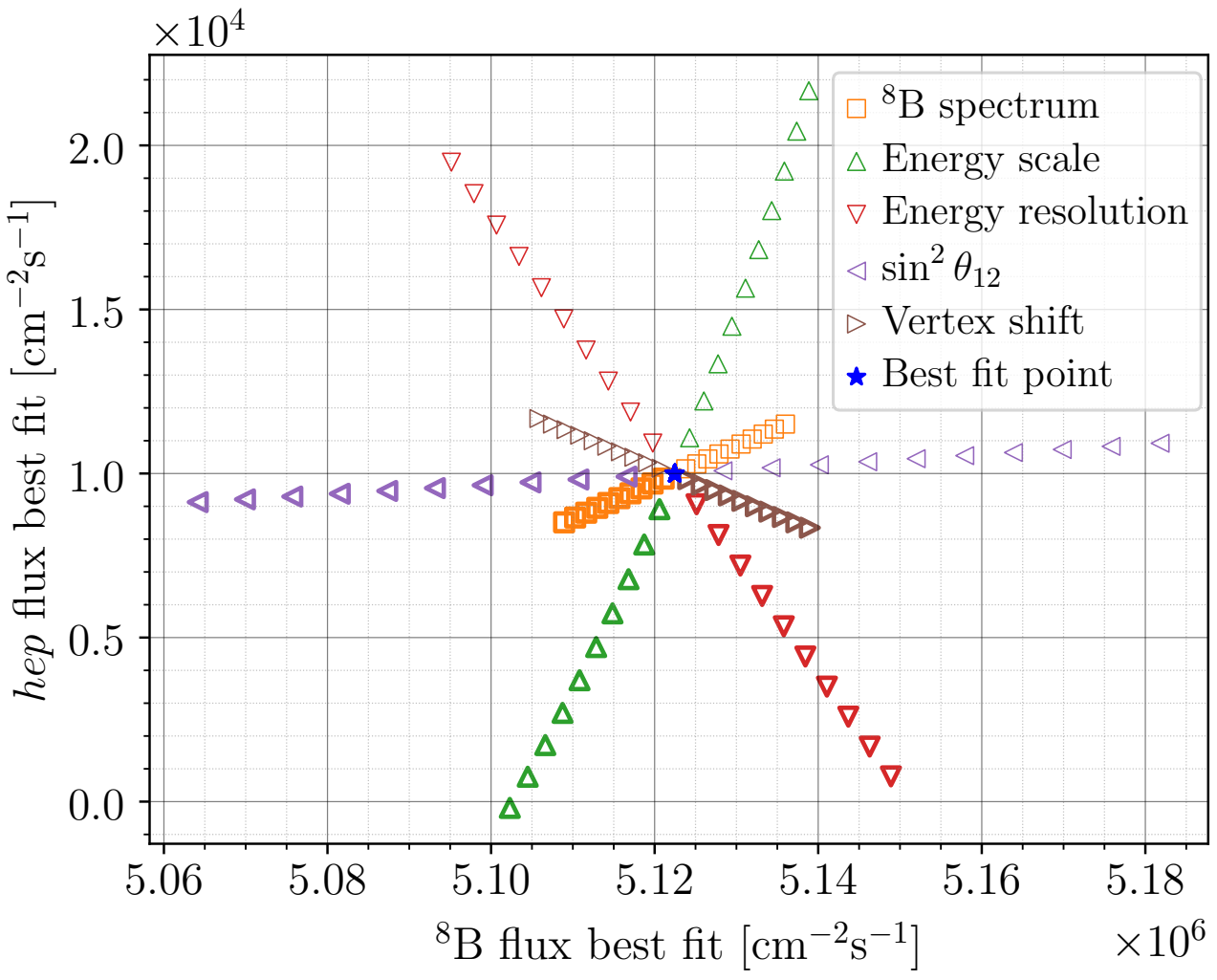}}
  \caption{Motion of the fitted $\Phi_{\B8}$ and $\Phi_{hep}$ under the
  leading systematic pulls. Starting from the star, which marks the global
  $\chi^2$ minimum, one nuisance parameter is varied from $-1\sigma$ to
  $+1\sigma$ while all other pulls are fixed at their best-fit values.
  Thick marker outlines denote positive pull values. Only sources with
  visible impact on the fitted values are shown.}
  \label{fig:systeffect}
\end{figure}

Figure~\ref{fig:systsummary} summarizes the impact of individual systematic
parameters on $\Phi_{hep}$, while Fig.~\ref{fig:systeffect} shows how the leading
pulls move the fitted $\Phi_{\B8}$ and $\Phi_{hep}$. The dominant
contributions come from uncertainties in the detector energy scale and energy resolution, which
distort the energy spectra near the \B8 endpoint and therefore most strongly
affect the \B8--\hep separation power. Increasing either of them lowers the
fitted $\Phi_{hep}$, consistent with the endpoint distortion shown in
Fig.~\ref{fig:energysys-combined}(a). The statistical uncertainty is the next-largest
contribution, while the \B8 spectral-shape, vertex-shift, oscillation-parameter,
and background-shape effects are smaller. The quadratic sum of the individual
systematic shifts is larger than the total $\sigma_{\rm tot}$ because the full
fit allows partial cancellation among different nuisance parameters.

\begin{figure}[tp]
  \centering
  \resizebox{\linewidth}{!}{\renewcommand\sffamily{}\input{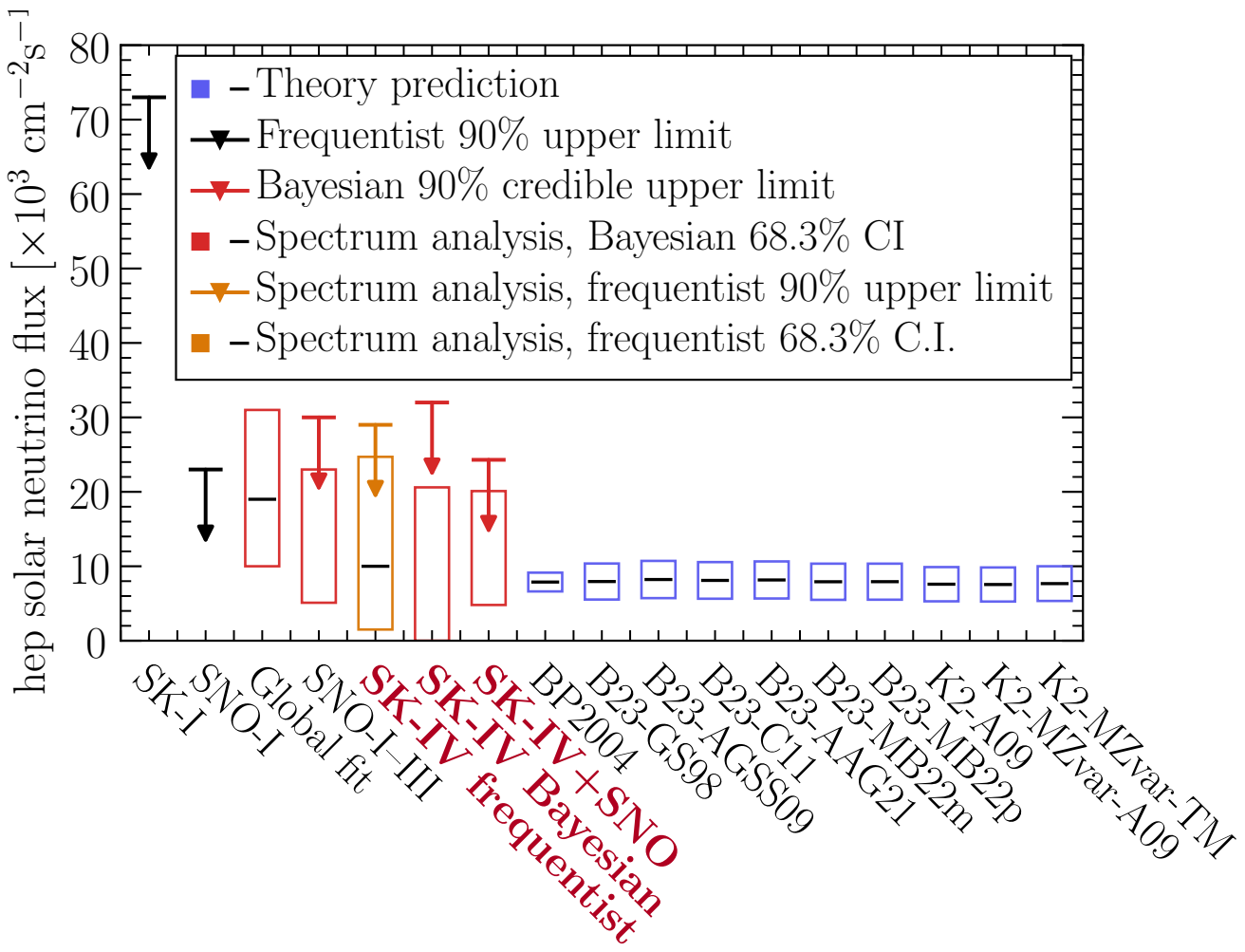}}
  \caption{Summary of SSM predictions and experimental measurements, including
  this analysis. The SK-IV+SNO entries denote the Bayesian combination
  described in Sec.~\ref{sub:bayesian}. Boxes represent 68.3\% confidence
  or credible intervals, with a black line indicating the central value where
  reported, while lines with arrows represent upper limits. The SNO and
  present Bayesian intervals are HPD intervals. Red labels indicate this work.}
  \label{fig:comparison}
\end{figure}

Figure~\ref{fig:comparison} compares this result with theoretical predictions
and previous experimental results.
The SK-IV 90\% C.L. upper limit
\(\Phi_{hep}<\SI{29e3}{\flux}\), improves on the original SK-I result
\(\Phi_{hep}<73\times10^{3}~\mathrm{cm}^{-2}\mathrm{s}^{-1}\) reported in
Ref.~\cite{Super-Kamiokande:2005wtt} and is at the same level as the current
best dedicated limit from the full three-phase SNO analysis~\cite{PhysRevD.102.062006}.
The best-fit central value,
\(\Phi_{hep}=\SI{10(15:8)e3}{\flux}\), is consistent with both zero \hep flux and the
standard-solar-model expectation, and is also compatible with the global solar neutrino fit result
\(\Phi_{hep}=19^{+12}_{-9}\times10^3~\mathrm{cm}^{-2}\mathrm{s}^{-1}\)~\cite{Bergstrom:2016cbh}.
Unlike the three-phase SNO interval, which is reported as a Bayesian credible
interval after marginalizing the nuisance parameters~\cite{PhysRevD.102.062006},
the present limit is obtained from a profiled frequentist likelihood with
Gaussian-constrained nuisance parameters. The SK-IV result therefore provides an
independent frequentist constraint on the \hep flux using the elastic-scattering
channel, without imposing a Bayesian prior on the \hep flux. The detector response and systematic-uncertainty structure
also differ from those of SNO.
Within dedicated solar-\hep searches based on a
spectral analysis, this provides the most stringent
frequentist upper limit to date.

\section{Prospects}
\label{sec:prospects}

To quantify discovery power, we define the median \(\Delta\chi^2(0)\) for
pseudoexperiments generated with
\(\Phi_{hep}^{\rm true}=\Phi_{hep}^{\rm BP2004}=\SI{7.88e3}{\flux}\) as the
discovery sensitivity. The pseudoexperiments use the same profile construction
as Eqs.~\eqref{eq:fc_profile_point} and \eqref{eq:fc_toy_generation}. For
qualitative comparisons, we also use an Asimov data set, in which each bin
count is set to its expectation and the subsidiary measurements are fixed at
their profiled expectations~\cite{cowan_asymptotic_2011}. Although the
asymptotic approximation is not exact at
\(\Phi_{hep}^{\rm true}\), its \(\Delta\chi^2(0)\) remains a useful sensitivity
diagnostic.

The shape difference between \B8 and \hep solar-angle PDFs also provides separation
power beyond the recoil-energy spectrum. We tested this with one Asimov data set
generated from the nominal component-separated angular PDFs below
\SI{17}{MeV}. Fitting it with the same PDFs gives
\(\hat\Phi_{hep}=1.00\Phi_{hep}^{\rm true}\) and
\(\Delta\chi^2(0)=0.38\). Using a common \B8--\hep angular PDF in the fit gives
\(\hat\Phi_{hep}=0.95\Phi_{hep}^{\rm true}\) and reduces
\(\Delta\chi^2(0)\) to 0.34. A study of 5,000 paired pseudoexperiments gives
median \(\Delta\chi^2(0)\) values of \(0.34\pm0.02\) and \(0.31\pm0.02\),
and mean \(\hat\Phi_{hep}/\Phi_{hep}^{\rm true}\) values of \(0.99\pm0.03\)
and \(0.94\pm0.03\), for the separated and common PDFs, respectively. The gain
is modest for SK-IV but should increase in future
elastic-scattering measurements as improved energy and angular resolutions
preserve more component-dependent directional information.

To study future prospects, we scale the exposure, non-solar-neutrino background
above 16~MeV, energy-response systematic uncertainties, energy resolution, and
angular resolution. Here, energy-response systematics refer to uncertainties in
the energy scale and energy resolution.
The result indicates that the most effective and realistic path to improvement
is increased exposure, achieved by combining data from multiple SK periods and
expanding the fiducial volume. Further gains could come from stronger
spallation rejection, reduced energy response systematics, improved intrinsic
energy resolution, and improved angular resolution. No single change is likely
to be sufficient for discovery, but gains in all of these areas could substantially
increase the significance.

The sensitivity study motivates both a combined analysis of existing SK data, which is currently
in progress, and future measurements with next-generation detectors.
DUNE has long been identified as a promising solar-\hep experiment
because liquid argon provides a charged-current channel, detailed electron
reconstruction, and deep shielding~\cite{DUNE2016,Capozzi:2018dat}. Dedicated
liquid-argon concepts such as SoLAr further develop that direction~\cite{Parsa:2022mnj}.
Hyper-Kamiokande should also extend the sensitivity to
the endpoint region of the solar neutrino spectrum by substantially increasing
water-Cherenkov statistics while preserving the directional advantages of the
elastic-scattering channel~\cite{Hyper-Kamiokande:2018ofw}.

\section{Conclusion}
\label{sec:conclusion}
We have presented a search for solar \hep neutrinos using the full SK-IV
solar neutrino data set, corresponding to 2970 live days. This analysis uses a
single two-dimensional binned Poisson likelihood in reconstructed
recoil-electron energy and solar angle. By comparison, the standard SK
oscillation analysis extracts the signal with an unbinned solar-angle
likelihood and approximates the resulting spectral likelihood with a Gaussian
$\chi^2$ to reduce the computational cost. In the present fit, \B8 and \hep are
distinct components, and the dominant detector and physics uncertainties are
incorporated as correlated nuisance parameters that deform the full 2D
templates rather than independent per-energy-bin signal counts. This approach
uses the spectral shape and oscillation parameters as inputs to measure the
\hep flux, enhances the sensitivity of \hep searches in SK data, and provides a
clear framework for solar-\hep searches in next-generation experiments such as
Hyper-Kamiokande.

The frequentist fit gives
\(\Phi_{hep}=\SI{10(15:8)e3}{\flux}\) with Feldman--Cousins 68.3\% confidence
bounds and a one-sided
90\% C.L. upper limit of \(\Phi_{hep}<\SI{29e3}{\flux}\).
The observed excess over the zero-flux hypothesis has a one-sided
Gaussian-equivalent significance of \(0.8\sigma\)
(\(1.2\sigma\) under a two-sided convention).
The Bayesian SK-IV-only
analysis gives the 68.3\% HPD credible interval
\(\Phi_{hep}\in[0,21]\times10^3\,\si{\flux}\) and the 90\% credible upper limit
\(\Phi_{hep}<\SI{32e3}{\flux}\); the SK-IV+SNO Bayesian combination gives
\(\Phi_{hep}\in[4.8,20]\times10^3\,\si{\flux}\) and
\(\Phi_{hep}<\SI{24e3}{\flux}\), respectively. These results are consistent with zero \hep flux, standard-solar-model
predictions, existing dedicated experimental limits from SNO, and global
solar-model constraints. The dominant limitations arise from the energy scale
and energy resolution uncertainties near the \B8 endpoint. Further increases in exposure,
reductions in spallation backgrounds, better control of energy response systematics
and improvements in energy and angular resolutions could substantially improve the
sensitivity and bring SK-like searches closer to \hep discovery. The
study also shows that retaining separate \B8 and \hep angular PDFs provides a
modest sensitivity gain that should increase as detector resolution improves.

\section{Acknowledgements}

We gratefully acknowledge the cooperation of the Kamioka Mining and Smelting Company. The Super-Kamiokande experiment has been built and operated from funding by the Japanese Ministry of Education, Culture, Sports, Science and Technology; the U.S. Department of Energy; and the U.S. National Science Foundation. Some of us have been supported by funds from the National Research Foundation of Korea (NRF-2009-0083526, NRF-2022R1A5A1030700, NRF-2022R1A3B1078756, RS-2025-00514948) funded by the Ministry of Science, Information and Communication Technology (ICT); the Institute for Basic Science (IBS-R016-Y2); and the Ministry of Education (2018R1D1A1B07049158, 2021R1I1A1A01042256, RS-2024-00442775); the Japan Society for the Promotion of Science; the National Natural Science Foundation of China (Grants No. 12375100 and 12521007); the Spanish Ministry of Science, Universities and Innovation (grant PID2021-124050NB-C31); the Natural Sciences and Engineering Research Council (NSERC) of Canada; the Scinet and Digital Research of Alliance Canada; the National Science Centre (UMO-2018/30/E/ST2/00441 and UMO-2022/46/E/ST2/00336) and the Ministry of  Science and Higher Education (2023/WK/04), Poland; the Science and Technology Facilities Council (STFC) and Grid for Particle Physics (GridPP), UK; the European Union’s Horizon 2020 Research and Innovation Programme H2020-MSCA-RISE-2018 JENNIFER2 grant agreement no.822070, H2020-MSCA-RISE-2019 SK2HK grant agreement no. 872549; and European Union's Next Generation EU/PRTR  grant CA3/RSUE2021-00559; the National Institute for Nuclear Physics (INFN), Italy.

We thank Masanobu Kunitomo of Kurume University for discussions of \hep
neutrino fluxes from his latest solar models. This work is partially supported by JSPS KAKENHI Grant Numbers 24K00654.

\bibliography{ref}

\section{Appendix}
\label{sec:appendix}
\subsection{Details of the signal-template construction}
\label{sub:appendix:signalPDF}
Let $E_\nu$ be the neutrino energy and $x\equiv\cos\theta_\odot$ the reconstructed solar angle.
For each flavor $\alpha\in\{e,\mu\}$, we define an effective response
$P_{\alpha}(E_e,x\mid E_\nu)$ that includes the elastic-scattering cross-section, detector
response, selection efficiency, and SK-IV exposure. To align with the notation in the main text, we denote the
corresponding oscillation-weighted kernel by
\begin{equation}
\label{eq:r_surv_def}
\begin{aligned}
P^\nu_{\mathrm{surv}}(E_e,x\mid E_\nu)
&\equiv P_{ee}(E_\nu)\,P_{e}(E_e,x\mid E_\nu)\\
&\quad+\bigl(1-P_{ee}(E_\nu)\bigr)\,P_{\mu}(E_e,x\mid E_\nu).
\end{aligned}
\end{equation}
The oscillated, flux-normalized expectation in reconstructed variables is then
\begin{equation}
\label{eq:f_osc_2d}
f^{\nu,\mathrm{osc}}(E_e,x)
=
\int_0^\infty \! \mathrm{d}E_\nu\,
f^\nu(E_\nu)\,P^\nu_{\mathrm{surv}}(E_e,x\mid E_\nu),
\end{equation}
where $f^\nu(E_\nu)$ is the unit-normalized neutrino spectrum for component $\nu$. The corresponding
reconstructed-energy spectrum is
\begin{equation}
\label{eq:f_osc_1d}
f^{\nu,\mathrm{osc}}(E_e)=\int_{-1}^{1}\mathrm{d}x\, f^{\nu,\mathrm{osc}}(E_e,x),
\end{equation}
and the effective reconstructed-energy oscillation factor used in the main text is defined by
\begin{equation}
\label{eq:psurv_def}
P_\mathrm{surv}^{\nu}(E_e)\equiv \frac{f^{\nu,\mathrm{osc}}(E_e)}{f^\nu(E_e)},
\end{equation}
with $f^\nu(E_e)$ the corresponding unoscillated recoil-electron spectrum.

The energy-conditioned solar-angle PDF is therefore
\begin{equation}
\label{eq:Econdpdf}
\begin{aligned}
p^\nu(x\mid E_e)
&\equiv
\frac{f^{\nu,\mathrm{osc}}(E_e,x)}{f^{\nu,\mathrm{osc}}(E_e)}
\\
&=
\frac{\int_{0}^{\infty}\mathrm{d}E_\nu\, f^\nu(E_\nu)\,P^\nu_{\mathrm{surv}}(E_e,x\mid E_\nu)}
{\int_{-1}^{1}\mathrm{d}u\int_{0}^{\infty}\mathrm{d}E_\nu\, f^\nu(E_\nu)\,P^\nu_{\mathrm{surv}}(E_e,u\mid E_\nu)}.
\end{aligned}
\end{equation}
If a factor multiplying the kernel were constant in $E_\nu$, it would cancel exactly between the
numerator and denominator of Eq.~\eqref{eq:Econdpdf}. In the present analysis, the approximation
is supported by two facts. First, in the high-energy non-upturn region relevant to the \hep search,
$P_{ee}(E_\nu)$ varies slowly with neutrino energy. Second, the energy and angular resolutions smear out much of the residual oscillation-induced difference
in the conditional solar-angle shape.

This point was checked with dedicated numerical comparisons using toy MC and numerical integration between $\dfrac{f^{\nu, \rm osc}(E_e,x)}{f^{\nu, \rm osc}(E_e)}$ and $\dfrac{f^{\nu}(E_e,x)}{f^{\nu}(E_e)}$. In idealized calculations without detector smearing the difference is more
visible at low energies, while after including the full SK-IV energy and angular resolutions the discrepancy becomes
sufficiently small. These numerical studies support the use of the
non-oscillated conditional PDF in the nominal analysis. The approximation can therefore be written as
\begin{equation}
\label{eq:adiabatic_cancel}
p^\nu(x\mid E_e)
= \frac{f^{\nu, \rm osc}(E_e,x)}{f^{\nu, \rm osc}(E_e)}
\approx
\frac{f^{\nu}(E_e,x)}{f^{\nu}(E_e)}.
\end{equation}

Thus, $p^\nu(x\mid E_e)$ constructed from non-oscillated MC can be used as
the solar-angle PDF in Eq.~(\ref{eq:SignalPDF}).

The neutrino spectrum $f^\nu(E_\nu)$ does not cancel in the same way between \B8 and \hep because
the differences between their spectral shapes and endpoints are large enough. Consequently, separate energy-conditioned PDFs
$p^{\B8}(x\mid E_e)$ and $p^{\hep}(x\mid E_e)$ are required.

\subsection{Numerical convolution for the \texorpdfstring{\B8}{8B} spectrum and energy systematics}
\label{sub:appendix:convolution}

The \B8 spectral-shape uncertainty is propagated by converting the nominal
and shifted input neutrino spectra to recoil-electron spectra, then folding
them with the nominal detector energy response. Let \(E\) be the true recoil-electron total
energy, \(T=E-m_e\), and \(E_e\) the reconstructed total energy used in the
main text. For the unoscillated \(\pm1\sigma\) input spectra
\(\varphi^{\B8,\pm}(E_\nu)\) from Ref.~\cite{Winter2006}, the
recoil spectra per target electron are
\begin{align}
q^{\B8,\pm}(E)&=
\int_{E_{\nu,\min}(T)}^{E_{\nu,\max}^{\B8}}
\varphi^{\B8,\pm}(E_\nu)
\frac{\dif\sigma_{\nu_e e}(E_\nu,E)}{\dif E}\,\dif E_\nu,
\label{eq:energyconvolution-recoil}\\
E_{\nu,\min}(T)&=\frac{T+\sqrt{T^2+2m_eT}}{2}.
\end{align}
The differential cross section includes radiative corrections. The numerical
upper limit \(E_{\nu,\max}^{\B8}=\SI{18.5}{MeV}\) lies above the \B8 spectral
endpoint.

For the nominal detector response, the convolved content of reconstructed-energy
bin \(I_i\) is
\begin{align}
N_i^{\B8,\pm}&=\int_{I_i}\dif E_e
\int_{\SI{0.520}{MeV}}^{\SI{25}{MeV}}\dif E\,
q^{\B8,\pm}(E)\notag\\
&\quad\times G\!\left(E_e;E,\sigma(E)\right),
\label{eq:energyconvolution}\\
G(E_e;\mu,\sigma)&=\frac{1}{\sqrt{2\pi}\sigma}
\exp\!\left[-\frac{(E_e-\mu)^2}{2\sigma^2}\right],
\end{align}
where \(\sigma(E)\) is given in Eq.~(\ref{eq:skiv-energy-resolution}). The
integrals are evaluated as sums on \SI{1}{keV} grids. Overall exposure and
target-electron factors cancel in the shifted-to-nominal ratios.

The same expressions with the nominal input spectrum
\(\varphi^{\B8,0}\) give \(q^{\B8,0}\) and \(N_i^{\B8,0}\).
In each energy bin, the response used in Eq.~(\ref{eq:systdiff}) is
\begin{equation}
\epsilon^{\B8,\pm}_{{\rm \B8\ spec}}
=\frac{N_i^{\B8,\pm}}{N_i^{\B8,0}}-1.
\label{eq:b8-spectrum-response}
\end{equation}
These fractional responses are applied to the nominal oscillated MC
templates, leaving the conditional solar-angle PDF unchanged.

For energy-scale and energy-resolution shifts, the same construction gives
\(N_i^\nu\) separately for \(\nu\in\{\B8,\hep\}\), using the nominal
input spectra. The \hep integration extends to
\(E_{\nu,\max}^{\hep}=\SI{20}{MeV}\), above its spectral endpoint.
The Gaussian mean and width are replaced by
\begin{align}
\mu(E)&=E\left(1+0.0042\,\delta_{\rm scale}\right),\\
\sigma_\delta(E)&=\sigma\!\left(\mu(E)\right)
\left[1+\delta_{\rm resolution}U_r(E)\right],
\label{eq:energyconvolution-systematics}\\
U_r(E)&=\frac{1}{100}
\left|-0.239154+0.355775E-0.00993887E^2\right|,
\end{align}
where energies are in MeV. The energy-scale shift is applied before the
nominal resolution is evaluated, while the fractional resolution uncertainty
\(U_r\) is evaluated at the unshifted true energy. For each source \(X\),
one pull is scanned with the other held at zero. The resulting ratios
\(N_i^\nu(\delta_X)/N_i^\nu(0)-1\) are fitted by the fifth-order functions
in Eq.~(\ref{eq:energy-systematic-response}). These responses are applied
to the nominal oscillated templates and combined additively as in
Eq.~(\ref{eq:systmorph}).

\subsection{Fitter implementation and independent cross-check}
\label{sub:appendix:fitter}

For fixed \(\{\delta_X\}\), the conditional fit in
$(\Phi_{\B8},\Phi_{hep},\{B_i\})$ is solved with the Poisson GLM described in Sec.~\ref{sub:fitter},
while an outer L-BFGS-B minimizer updates the pull parameters within
\(\delta_X\in[-5,5]\). The same outer-inner procedure is repeated at each fixed
$\Phi_{hep}$ when constructing the profiled $\chi^2(\Phi_{hep})$ curve.

The quoted result is obtained from a fourth-order polynomial fit to the 25 scanned profile
points. The minimum and likelihood-ratio crossings are read from this smooth representation rather than
from a single raw optimizer point. The offset between the direct optimizer minimum and the quoted
$\Phi_{hep}^{\mathrm{best}}$ from the smoothed profile is numerically negligible.

As an implementation cross-check, we built an alternative fitter in PyMC with the same binned
Poisson likelihood and Gaussian pull terms, imposing $\Phi_{\B8},\Phi_{hep},B_i \geqslant 0$
constraints~\cite{pymc_2023}. Applied to the SK-IV data, the resulting profiled $\chi^2$
curve agrees well with the optimizer-GLM minimizer. The PyMC result has a
0.15\% shift in the central value compared to the optimizer-GLM result, which
is much smaller than the quoted uncertainty and does
not affect the final reported flux.

\end{document}